\documentclass[%
 aip,
 pof,
 citeautoscript,
 amsmath,amssymb,
 reprint,%
]{revtex4-1}

\usepackage{graphicx}
\usepackage{dcolumn}
\usepackage{bm}

\usepackage[utf8]{inputenc}
\usepackage[T1]{fontenc}
\usepackage{mathptmx}
\usepackage{etoolbox}
\graphicspath{{./}{figures/}}

\makeatletter
\def\@email#1#2{%
 \endgroup
 \patchcmd{\titleblock@produce}
  {\frontmatter@RRAPformat}
  {\frontmatter@RRAPformat{\produce@RRAP{*#1\href{mailto:#2}{#2}}}\frontmatter@RRAPformat}
  {}{}
}%
\makeatother
\usepackage[hidelinks]{hyperref}
\ifdefined\pdfmapfile
  \IfFileExists{g3inr-t1.map}{\pdfmapfile{=g3inr-t1.map}}{}
\fi
\hypersetup{
  pdftitle={Geometry-Generalizable Generative Implicit Neural Representation for Reconstructing Multiple Fields from Sparse Velocity Measurements},
  pdfauthor={Jiawei Wu, Wang Han, Lijun Yang},
  pdfsubject={Physics of Fluids (PoF)}
}

\makeatletter
\ifdefined\preprintsty@sw
\newenvironment{widefloats}{\onecolumngrid@push}{\onecolumngrid@pop}
\newcommand{\reprintonly}[1]{\preprintsty@sw{}{#1}}
\newcommand{\fullpagebreak}{\reprintonly{\onecolumngrid@push\clearpage\onecolumngrid@pop}}
\newcommand{\ratetablesetup}{\preprintsty@sw{\footnotesize\renewcommand{\arraystretch}{0.92}}{}}
\else
\newenvironment{widefloats}{}{}
\newcommand{\reprintonly}[1]{}
\newcommand{\fullpagebreak}{}
\newcommand{\ratetablesetup}{}
\fi
\makeatother

\newcommand{\ratefield}[1]{\makebox[0.8em][l]{$#1$}}
\newlength{\ratewidth}
\newcommand{\ratepair}[2]{%
  \makebox[\ratewidth][r]{$#1$}$\mkern1mu{\pm}\mkern1mu$\makebox[\ratewidth][l]{$#2$}}
\newcommand{\obs}{\mathcal{O}}

\newcommand{\Nu}{\mathrm{Nu}}
\newcommand{\Gr}{\mathrm{Gr}}
\newcommand{\R}{\mathbb{R}}
\begin{document}

\title[G3INR for Reconstructing Multiple Fields]{Geometry-Generalizable Generative Implicit Neural Representation for Reconstructing Multiple Fields from Sparse Velocity Measurements}
\author{Jiawei Wu}
\affiliation{School of Astronautics, Beihang University, \mbox{Beijing 100191, China.}}
\author{Wang Han\textsuperscript{*}}
\email[Corresponding author. ]{drwanghan@buaa.edu.cn}
\affiliation{School of Astronautics, Beihang University, \mbox{Beijing 100191, China.}}
\affiliation{National Key Laboratory of Aerospace Liquid Propulsion, Beihang University, \mbox{Beijing 100191, China.}}
\author{Lijun Yang}
\affiliation{School of Astronautics, Beihang University, \mbox{Beijing 100191, China.}}
\affiliation{National Key Laboratory of Aerospace Liquid Propulsion, Beihang University, \mbox{Beijing 100191, China.}}

\date{\today}

\begin{abstract}
Reconstructing flow fields from sparse measurements is particularly challenging for geometries not encountered during training.
In many flow experiments, velocity measurements are readily available, whereas simultaneous measurements of pressure, temperature, and other physical fields are often difficult.
We propose a geometry-generalizable generative implicit neural representation (G3INR) to reconstruct multiple fields from sparse velocity measurements at a single instant.
The model uses cross-attention to relate the measured velocities to the geometry. A shared decoder predicts all fields at each location. Conditional rectified flow in latent space generates multiple reconstructions for the same geometry, flow conditions, and measurements. We use the differences among these reconstructions to identify regions where errors may be large.
To test how well G3INR reconstructs multiple fields in new geometries, we consider four flows: unsteady pipe flow, flow around airfoils, channel flow past obstacles, and mixed convection in a lid-driven cavity.
Across all four datasets, G3INR accurately captures the main flow structures in geometries unseen during training. From sparse velocity measurements, it also reconstructs unmeasured fields such as pressure, temperature, and turbulent kinematic viscosity.
Even when reference fields are unavailable, the sample standard deviation across reconstructions generated by rectified flow can help locate regions with large errors.
\end{abstract}
\maketitle

\section{Introduction}\label{sec:introduction}

In the design and analysis of fluid systems, it is often necessary to determine how the flow varies with the geometry. For example, in a heat exchanger, changing the tube spacing alters the flow between the tubes and affects both the pressure drop and the rate of heat transfer. The spatial distributions of velocity, pressure and temperature help explain how these changes arise. In practice, however, it is difficult to measure all three fields simultaneously. Velocity measurements, obtained for instance from the motion of tracer particles~\cite{adrian1991}, may be available at only a few locations, while pressure and temperature remain unmeasured.

A fixed probe may lie in the boundary layer for one wall shape and in the outer flow for another. Changing the wall shape can therefore alter both the spatial correlations used to infer the flow between probes~\cite{everson1995,buithanh2004,gunes2006,nekkanti2023,zhang2022} and the locations where velocity measurements are most informative~\cite{manohar,mi2026spectral}. If the probes measure only velocity, we must also infer pressure and temperature throughout the domain. In unsteady flows, for example, reconstructing pressure often requires the time derivative of velocity, which cannot be measured from a single snapshot~\cite{oudheusden2013,wang2025moving,barman2026,xu2026minimum}. More generally, relations between fields can be obtained from the governing equations~\cite{wang2021channel,raissi2019,karniadakis2021,hosseini2024,patel2024} or learned from data~\cite{mousavi2025gust,lin2026deepmmnet,turb,li2025propeller}. However, the relations learned for one geometry may not hold for another.

We group learning-based methods for reconstructing flows across geometries~\cite{zhang2025energy,fluidsplat,gaia,zhu2026rotational} into three categories according to how they represent the flow in space. The first category uses structured grids~\cite{geofno,dafno2023,mo2025,li2023rotating,ozbay2023fr3d}. On a Cartesian grid, both the sensor locations and the region occupied by the body can change with geometry. Fukami et~al.~\cite{fukami2021} used Voronoi tessellation to map irregularly distributed measurements onto the grid. In their cylinder wake example, each grid point was assigned the vorticity measured at its nearest sensor. A convolutional neural network then reconstructed the vorticity field from the resulting image and a mask indicating the sensor locations. As the body shape varies, however, a grid point in the fluid for one geometry may fall inside the body for another. {\"O}zbay and Laizet~\cite{ozbay2022} addressed this by conformally mapping the domain around each body onto an annulus. The inner circle represents the body surface, irrespective of its shape. Using the same radial and angular discretization for each annulus, they reconstructed the flow around unseen bodies from surface pressure and wake velocity measurements.

Methods in the second category retain the unstructured mesh or point cloud of each domain~\cite{mgn,multiscale2022,pcno,transolver,kashefi2026,duthe2023}. A graph neural network can use the same rule to exchange information between neighboring nodes even when their number and positions vary from one mesh to another. Danciu et~al.~\cite{danciu2024} studied the flow in an engine cylinder, where the fluid domain changes as the piston moves. They represented each planar section by a graph whose number of nodes varied with the piston position. They first passed the sparse velocity measurements from node to node, then used a graph attention network to reconstruct both in-plane velocity components. Duth\'e et~al.~\cite{duthe2026} examined whether a model trained on one set of airfoils could reconstruct the flow around airfoils of different shapes. They represented each mesh cell by a node and connected adjacent cells by edges. They assigned the signed distance to the airfoil surface to each node and the relative positions of neighboring cells to each edge. The network combined information from neighboring cells with attention over the entire mesh to relate surface pressure to the flow farther from the wall. The model recovered both velocity and pressure around airfoils unseen during training. In both studies, the fields were reconstructed at the graph nodes.

In the third category, the physical fields are represented as functions of the spatial coordinates~\cite{deeponet2021,geom,gnot2023,implicit,coral,yi2026cassensing}. The points where the fields are evaluated (query locations) can thus be chosen independently of the sensors and adapted to each geometry. Santos et~al.~\cite{sense} developed the Senseiver, which summarizes the measurements and sensor locations in a fixed number of latent vectors. The decoder combines these vectors with the coordinates of each query point to estimate the field there. In the wake of a circular cylinder, they recovered the alternating vortices from sparse vorticity measurements. When the geometry changes, a given query point may be closer to or farther from the wall. The model must therefore account for the boundary shape. Even with the boundary specified, several flow fields may agree at the sensor locations. Generative models can produce several reconstructions from the same measurements~\cite{rybchuk2023,du2024,fundiff,genda,amoros2026guiding,lu2026posterior}. Differences among these reconstructions have been used to assess uncertainty~\cite{zhaoFSI,parikh2026wall}. Ji et~al.~\cite{geofunflow} used GeoFunFlow to reconstruct velocity and pressure around airfoils of different shapes. The mesh coordinates specified the airfoil shape. Given the sparse observations, a rectified flow model generated several sets of latent vectors. A decoder used each set to predict both fields at the query points. In a separate lid-driven cavity problem, they also inferred the shape of an obstacle from partial velocity measurements.

In the present study, the geometry and flow conditions are known. Although velocity measurements can provide information on pressure, temperature, and other unmeasured fields~\cite{barta2026snap,barta2025,toscano2025,frohberg2025}, the relations between these fields may change with the geometry. To reconstruct multiple fields on geometries unseen during training, we propose Geometry-Generalizable Generative Implicit Neural Representation (G3INR, Fig.~\ref{fig:method}). We use cross-attention to relate both velocity components measured at a single instant to the geometry around each sensor. A shared coordinate decoder uses a fixed number of latent vectors to predict all fields at each query point. Conditional rectified flow~\cite{rf} generates several sets of these vectors for the same measurements. We test whether the sample standard deviation across reconstructions helps locate regions of large error.

We train G3INR separately for unsteady pipe flow, flow around airfoils, channel flow past obstacles, and mixed convection in a lid-driven cavity. G3INR is compared with six baselines. The simplest combines radial basis function (RBF) interpolation of velocity with a neural network for the unmeasured fields. GINO~\cite{gino} maps the measurements onto a regular grid of latent vectors, while MeshGraphNets~\cite{mgn} and PCNO~\cite{pcno} operate directly on the mesh. Transolver~\cite{transolver} applies attention to groups of points, and Geom-DeepONet~\cite{geom} represents each field as a function of position. On unseen geometries, G3INR recovers the pressure difference across a pipe bend and locates the hottest fluid just upstream. Around airfoils, it captures the leading-edge suction peak and the narrow band of elevated turbulent kinematic viscosity in the wake. The sample standard deviations help locate large velocity errors in pipes and large pressure errors in channels.

\reprintonly{\newpage}
\section{Methods}\label{sec:method}

\subsection{Reconstruction from sparse velocity measurements}
\label{sec:problem}

We consider two-dimensional flows in geometries outside the training set. We know the geometry $G$ and the case parameters $\bm c$, which include the normalized time index for unsteady flows. At a single instant, $N_i$ sensors measure only the two velocity components $u$ and $v$. Let $\mathcal V$ denote the valid nodes or fluid cells, and let $S\subset\mathcal V$ denote the sensor locations. The observations are $\obs=\{(\bm x_i,u_i,v_i)\}_{i\in S}$ and the sampling fraction is $r=N_i/|\mathcal V|$.

At $N_o$ query locations $X_o$, we reconstruct $F$ fields, namely $u$, $v$, pressure $p$ and, where applicable, temperature $T$ or turbulent kinematic viscosity $\nu_t$. Table~\ref{tab:sets} in Appendix~\ref{sec:data} lists the inputs and unmeasured fields for each flow.

\begin{figure*}
  \centering
  \includegraphics[width=\linewidth]{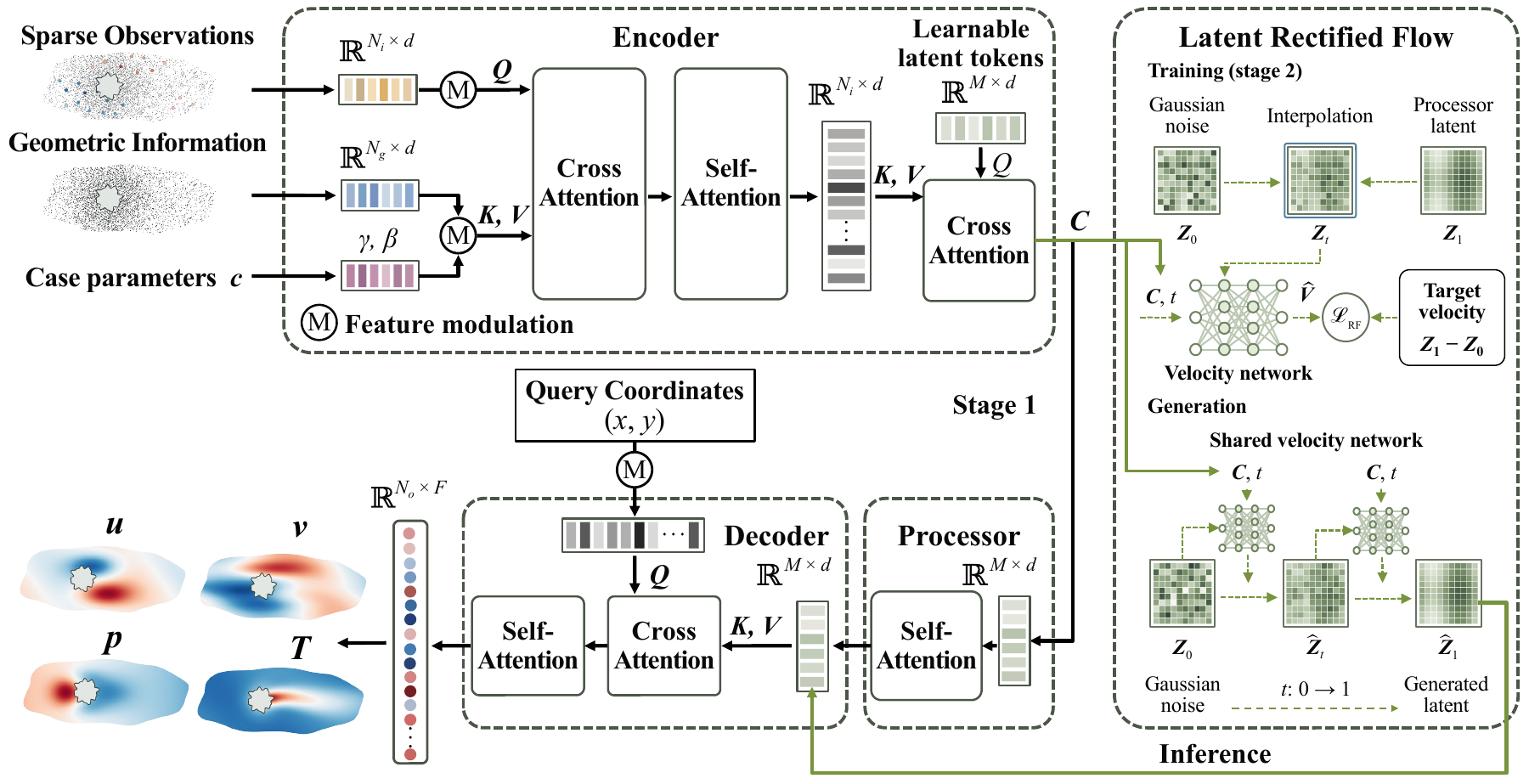}
  \caption{\label{fig:method}G3INR for point clouds. In each cross-attention block, $Q$, $K$ and $V$ denote queries, keys and values. The decoder uses either the processor output $Z_1$ or a sample $\widehat Z_1$ from the rectified flow. A circled M marks where $\bm c$ sets the scaling and shift of each feature.}
\end{figure*}

In the first stage (see Fig.~\ref{fig:method}), we train the encoder $E_\theta$, processor $P_\theta$ and decoder $D_\theta$ jointly using all $F$ fields as targets,
\begin{equation}
 \begin{gathered}
  C=E_\theta(G,\bm c,\obs),\qquad
 Z_1=P_\theta(C), \\
  \widehat Y_{\rm dir}=D_\theta(X_o,Z_1,\bm c).
 \end{gathered}
 \label{eq:direct}
\end{equation}
Here $\theta$ denotes the parameters of all three networks. The encoder combines the velocity measurements and geometry in $C$, which the processor converts into latent vectors $Z_1$. The decoder uses $Z_1$ to predict $\widehat Y_{\rm dir}$, an $N_o\times F$ array with one row per query point and one column per standardized field. In the second stage, we train a rectified flow to generate several estimates of $Z_1$ for the same $C$.

\subsection{Encoding geometry and sparse observations}
\label{sec:encoder}

A change in wall shape can alter the distance from a fixed sensor to the wall. We use cross-attention~\cite{attention} to relate each measurement to the surrounding geometry. A multilayer perceptron converts each sensor's coordinates and standardized velocities into a $ d$-dimensional vector, called a token. A second network forms a token for each of the $N_g$ geometry points from its coordinates and node label or wall distance.

To obtain $O$ from the observation tokens $O^0$ and $B$ from the geometry tokens $G^0$, we scale and shift each component $a$~\cite{film},
\begin{equation}
 a'=(1+\gamma)a+\beta .
 \label{eq:modulation}
\end{equation}

A linear layer computes separate coefficients for the two sets of tokens from $\mathrm{SiLU}(\bm c)$. For each component, $\gamma$ and $\beta$ are the same at all locations.

In cross-attention $\mathrm{CA}(A,B)$, $A$ supplies the queries and $B$ the keys and values. In $\mathrm{CA}(O,B)$, each sensor token is updated with a weighted sum of geometry features. The weights depend on the sensor and the geometry point. Two self-attention (SA) blocks then combine information across sensors. Finally, $M$ learned vectors $L$ collect this information by cross-attention~\cite{perceiverio},
\begin{equation}
 H=\mathrm{CA}(O,B),\qquad C=\mathrm{CA}\bigl(L,\mathrm{SA}^{2}(H)\bigr).
 \label{eq:pooling}
\end{equation}

Thus $H$ has one row per sensor, while $C$ always has $M$ rows of length $d$.

\subsection{Latent processing and joint field decoding}
\label{sec:decoder}

The processor applies $n_p$ self-attention blocks to $C$ to obtain $Z_1$. Query points may coincide with sensors or lie elsewhere. The decoder converts each query point's coordinates into a vector using a multilayer perceptron. Its own linear layer computes $\gamma$ and $\beta$ in Eq.~(\ref{eq:modulation}) from $\mathrm{SiLU}(\bm c)$. The resulting tokens $R$ combine the vectors in $Z_1$ by cross-attention. Two self-attention blocks then let each prediction depend on the other query points evaluated with it. A shared network $h_\theta$ predicts all $F$ fields at each point.

For FlowBench, convolutions over the full grid describe the obstacle boundary even where there are no sensors. Each grid token combines sensor data by cross-attention [Eq.~(\ref{eq:flowbench-pool}) in Appendix~\ref{app:flowbench}]. The Grashof number enters the decoder only through the latent vectors.

We standardize each field using its mean and standard deviation in the training set. We then average the squared errors over $N_o$ valid query points and $F$ fields in each case,
\begin{equation}
 \mathcal L_{\rm field}=\frac{1}{N_o F}\sum_{i=1}^{N_o}\sum_{f=1}^{F}
 \bigl(\widehat Y_{{\rm dir},if}-\widetilde y_{if}\bigr)^2 .
 \label{eq:loss}
\end{equation}
Here $\widetilde y_{if}$ is the standardized reference value of field $f$ at location $i$. We exclude padding and solid cells.

\subsection{Conditional rectified flow in latent space}
\label{sec:rf}

For a given encoder output $C$, the processor always returns the same latent state $Z_1=P_\theta(C)$. To generate several reconstructions from the same measurements, we hold the three trained networks fixed and train a conditional rectified flow (RF)~\cite{rf}.

RF learns to move a random initial state $Z_0$ towards $Z_1$. During training, we draw $Z_0$ from a standard Gaussian distribution and $t$ uniformly from $[0,1]$. Along the straight path between the two states,
\begin{equation}
 Z_t=(1-t)Z_0+tZ_1,\qquad \frac{\mathrm d Z_t}{\mathrm d t}=Z_1-Z_0 .
 \label{eq:path}
\end{equation}
Here $t$ measures progress along the path in latent space. The velocity $Z_1-Z_0$ is the rate of change of the latent state along this path. We fit the parameters $\phi$ of a four-block transformer $V_\phi(Z_t,t,C)$~\cite{dit} by minimizing the mean squared error between its output and this rate of change.

To reconstruct the fields, we encode the measurements once and keep $C$ fixed. For each of $K$ independent Gaussian initial states, we take eight Euler steps from $t=0$ to $t=1$. At each step, we add one-eighth of the predicted velocity in latent space. For draw $k$, we replace $Z_1$ in Eq.~(\ref{eq:direct}) with the final state $\widehat Z_1^{(k)}$ and use the same decoder and query points. Table~\ref{tab:inference-cost} in Appendix~\ref{app:cost} shows how computation time and memory use vary with $K$.

Let $y_{if}^{(k)}$ denote the $k$th prediction of field $f$ at location $i$ in physical units. We average the predictions at each point to reconstruct each field. For $K=1$, we use the single prediction. We compute the sample standard deviation only for $K>1$,
\begin{equation}
 \begin{gathered}
  \bar y_{if}=\frac{1}{K}\sum_{k=1}^K y_{if}^{(k)}, \\
  s_{f,i}=\left[\frac{1}{K-1}\sum_{k=1}^K \bigl(y_{if}^{(k)}-\bar y_{if}\bigr)^2\right]^{1/2}.
 \end{gathered}
 \label{eq:sample-std}
\end{equation}

With the exact velocity in latent space, all samples would reach the same $Z_1$ for a given $C$. The network approximates this velocity, so the reconstructions can differ. We test whether larger standard deviations indicate larger errors. We also check how often intervals around the mean contain the reference values (Table~\ref{tab:direct} in Appendix~\ref{app:rates}). By varying $K$, we examine how the number of reconstructions affects the error in the mean field (Table~\ref{tab:rf-draw-errors}) and our ability to locate large errors (Fig.~\ref{fig:rf-draws}).

\section{Results}\label{sec:results}

For each of the four datasets in Appendix~\ref{app:protocols}, we train G3INR separately and test it on geometries excluded from training. Given the geometry and flow conditions, we use sparse measurements of $u$ and $v$ at one instant to reconstruct the velocity between sensors and infer the other fields. In the Topo subset of SURF~\cite{surf}, we examine the pressure difference across a pipe bend and the location of the hottest fluid. For the airfoils in AirfRANS~\cite{airfrans}, we focus on the leading-edge suction peak and the turbulent kinematic viscosity in the wake. In ObstacleFlow, we vary the number, shape, and position of obstacles in a channel. We generated these channel flows in FEniCS on the meshes of Schm\"ocker et~al.~\cite{obstacle} In FlowBench~\cite{flowbench}, we examine how obstacle shape affects heat transfer from the bottom wall of the cavity.

We use all six baselines on SURF and ObstacleFlow. In the RBF method, a neural network infers the other fields from the interpolated velocity, coordinates, and flow conditions. MeshGraphNets exchanges information between connected mesh nodes. PCNO uses these connections to estimate gradients. Our AirfRANS point clouds lack mesh connectivity, so we use RBF, GINO, Transolver and Geom-DeepONet. On FlowBench, we compare G3INR directly with the reference solutions. Table~\ref{tab:training} in Appendix~\ref{sec:training} gives the training steps for each method. We weight all fields equally when averaging their relative $L_2$ errors [Eq.~(\ref{eq:error})].

\subsection{Unsteady flow and heat transfer in pipes (SURF)}

In SURF, pipes are straight or bent by up to $90^\circ$. The positions and angles of the two side inlets vary, as do the shapes and positions of the two heated bodies. The nearly straight pipe in Fig.~\ref{fig:straight} of Appendix~\ref{app:examples} contains a cylinder and an airfoil. In the bent pipe shown in Fig.~\ref{fig:bend}, the flow turns downwards past two heated airfoils. We infer pressure and temperature from the velocities at the 98 points shown in the top row (5\% of the nodes). In the reference solution, pressure is higher along the outer wall of the bend than along the inner wall, while the hottest fluid lies in a thin layer along the airfoils just upstream. Transolver and MeshGraphNets resolve this layer. The pressure fields differ more across methods. PCNO and GINO predict large pressure variations upstream of the bend where the reference pressure is nearly uniform. Although this pipe was excluded from training, G3INR recovers both the pressure difference across the bend and the extent of the hot layer.

Figure~\ref{fig:surf-rate} shows the mean errors over 512 snapshots from 66 pipes. At all five sampling rates, G3INR gives the smallest pressure error and MeshGraphNets the smallest temperature error (Table~\ref{tab:surf-rates}). MeshGraphNets has smaller velocity errors than G3INR at 5\% sampling, but more than twice its pressure error at every rate. In Fig.~\ref{fig:bend}, MeshGraphNets overestimates pressure near the upper side inlet and underestimates it between the airfoils. For G3INR, increasing the sampling rate from 1\% to 5\% reduces the pressure error from 49.27\% to 35.72\%. Even from 1\% to 10\%, its temperature error falls by only one percentage point. Adding sensors therefore improves G3INR's pressure estimates much more than its temperature estimates.

In Fig.~\ref{fig:surf-rate}(c), G3INR gives the lowest pressure error with noise-free velocity measurements. In practice, however, these measurements are subject to error. We therefore tested G3INR's robustness by adding Gaussian noise to both velocity components at inference, using the same sensors at 5\% sampling (Table~\ref{tab:noise} in Appendix~\ref{app:noise}). Even at 10\% noise, the mean error rose by only 0.26 percentage points for temperature and about one percentage point for each velocity component. The pressure error rose by 9.93 percentage points on average, although the median increase was only 1.22 points. Just five of the 512 snapshots accounted for about 80\% of the increase in mean pressure error. The velocity and temperature reconstructions were relatively insensitive to measurement noise, whereas the pressure error occasionally increased sharply.

\begin{widefloats}
\reprintonly{\clearpage}
\begin{figure*}[!htbp]
\centering
\includegraphics[width=0.875\linewidth]{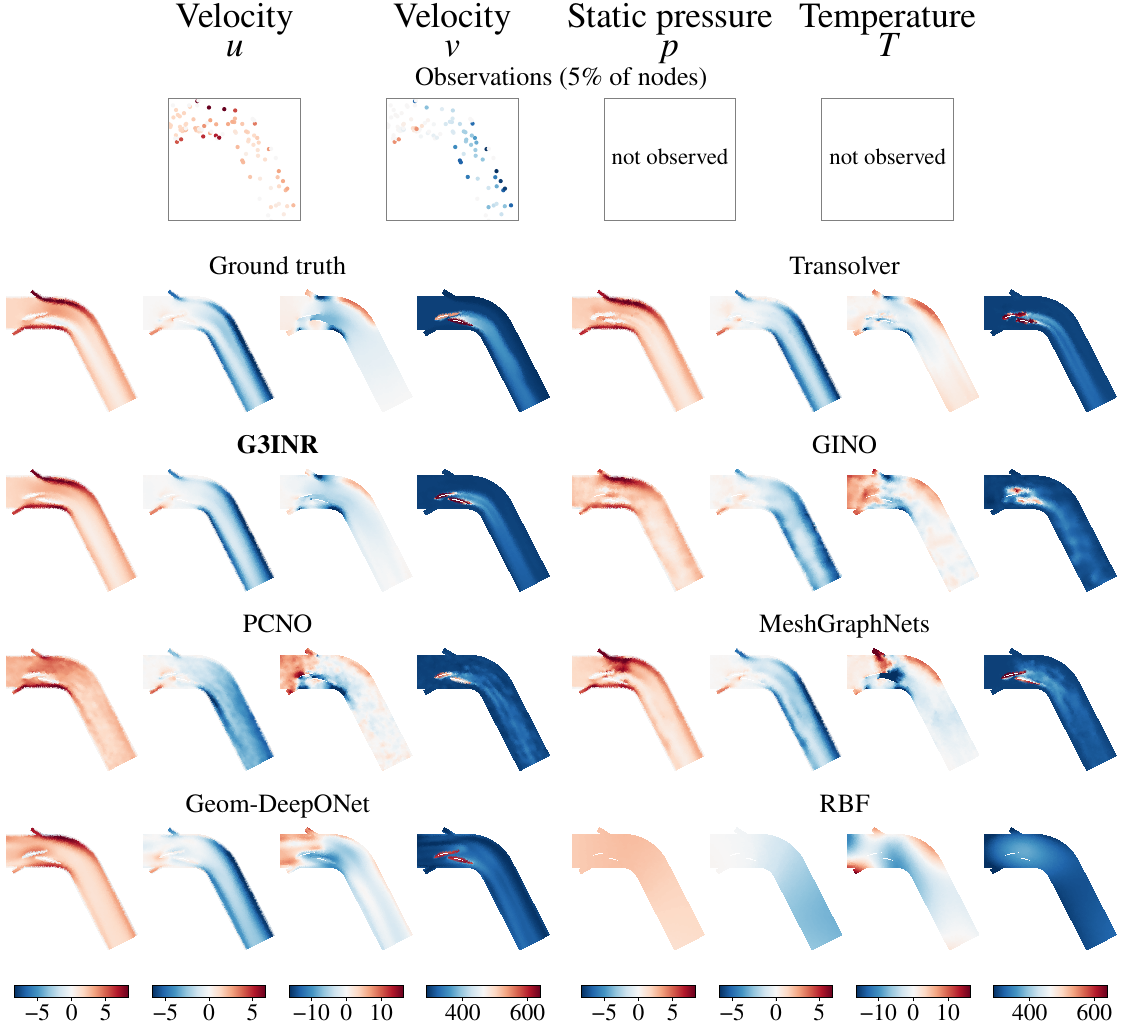}
\caption{\label{fig:bend}Bent SURF pipe dp588 at time index 150. The top row shows $u$ and $v$ at 98 sensors. Each field has the same color scale for the reference and all seven methods.}
\end{figure*}
\end{widefloats}

Figure~\ref{fig:joint-surf} in Appendix~\ref{app:joint} compares joint probability densities from G3INR and the reference solutions. The good overall agreement shows that G3INR preserves the statistical relationships linking speed to pressure and temperature. To see how much the measured velocities improve reconstruction, we retrained G3INR using only the pipe geometry, time, and thermal properties. We kept the sensor locations fixed and set both standardized velocity components to zero during training and inference. Without the measured velocities, the mean relative error exceeded 50\% for each velocity component and 100\% for pressure (Fig.~\ref{fig:ablation}). Measuring velocity at just 5\% of the nodes reduced the mean error in each velocity component by about 70\%. The mean errors in pressure and temperature fell by 70.5\% and 26.5\%, respectively. Sparse velocity measurements thus improve the reconstruction of all four fields, with the largest gains in velocity and pressure.

Adding the RF module turns the deterministic reconstruction model into a generative one. We can then reconstruct the velocity field several times from the same measurements and examine where the results differ most. For each snapshot, we used 32 reconstructions to compute the sample standard deviations $s_u$ and $s_v$ at each node.

Can these differences help locate large velocity errors? In each of 264 snapshots, we selected the 20\% of unmeasured nodes with the largest $s$ and, separately, the 20\% farthest from the nearest sensor. For each set, we divided the sum of squared velocity errors at the selected nodes by the sum over all unmeasured nodes [Eq.~(\ref{eq:capture})]. In Fig.~\ref{fig:surf-risk}(a--c), several regions of large $s$ near the heated bodies coincide with large velocity errors. Selecting nodes by $s$ captured more error than selecting them by distance in every snapshot. On average, the nodes selected by $s$ captured 64.2\% of the total squared velocity error, compared with 14.6\% for the nodes farthest from a sensor [Fig.~\ref{fig:surf-risk}(d)]. Even without the reference velocity field, the sample standard deviation across RF reconstructions can thus help locate large velocity errors in pipe flows.

\begin{widefloats}
\reprintonly{\clearpage}
\begin{figure*}[!htbp]
\begin{minipage}[t]{0.474\linewidth}
\centering
\includegraphics[width=\linewidth,trim=0 21 0 3,clip]{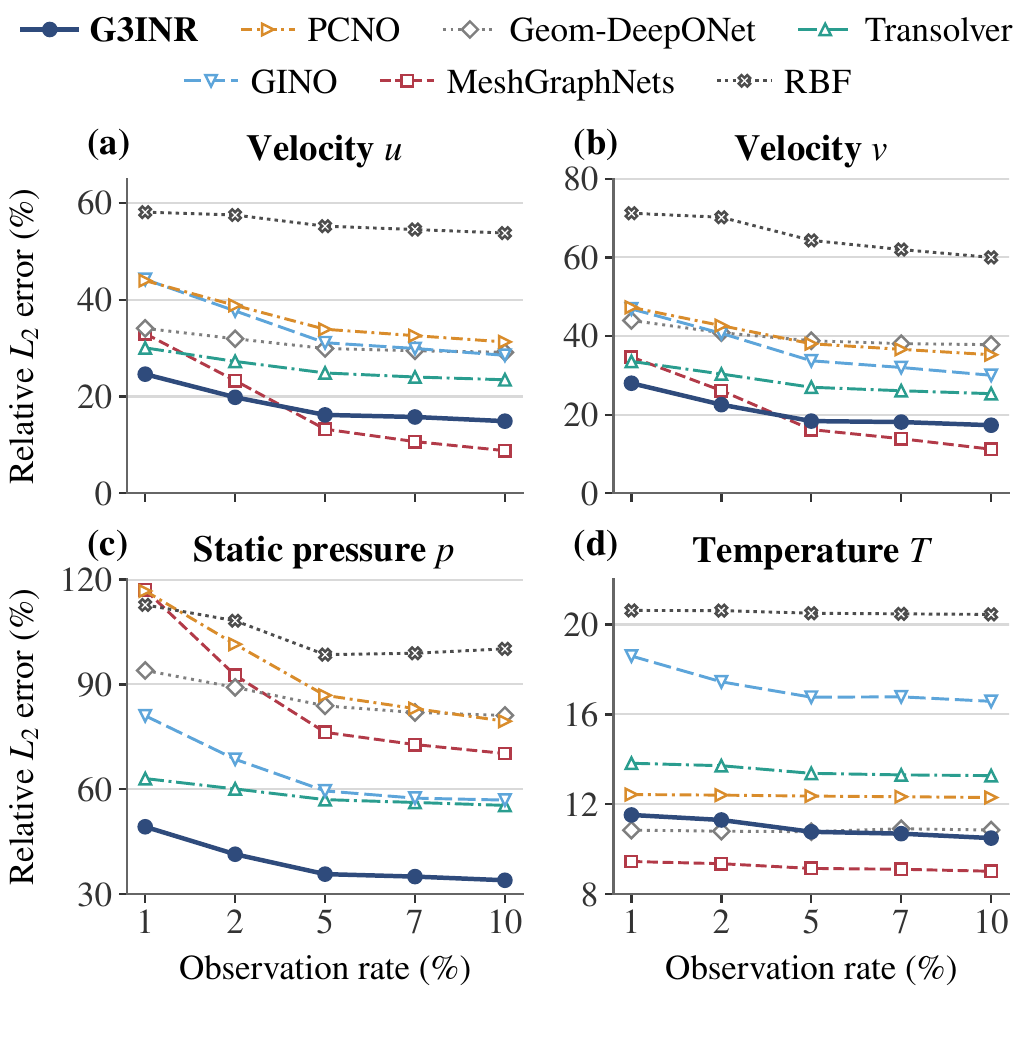}
\caption{\label{fig:surf-rate}Mean relative $L_2$ errors over 512 SURF snapshots from 66 pipes, computed after converting each field to physical units. The five sampling rates are equally spaced on the horizontal axis. Pressure and temperature axes start above zero. Table~\ref{tab:surf-rates} gives the standard deviations across snapshots.}
\end{minipage}\hfill
\begin{minipage}[t]{0.474\linewidth}
\centering
\includegraphics[width=\linewidth,trim=0 23 3 0,clip]{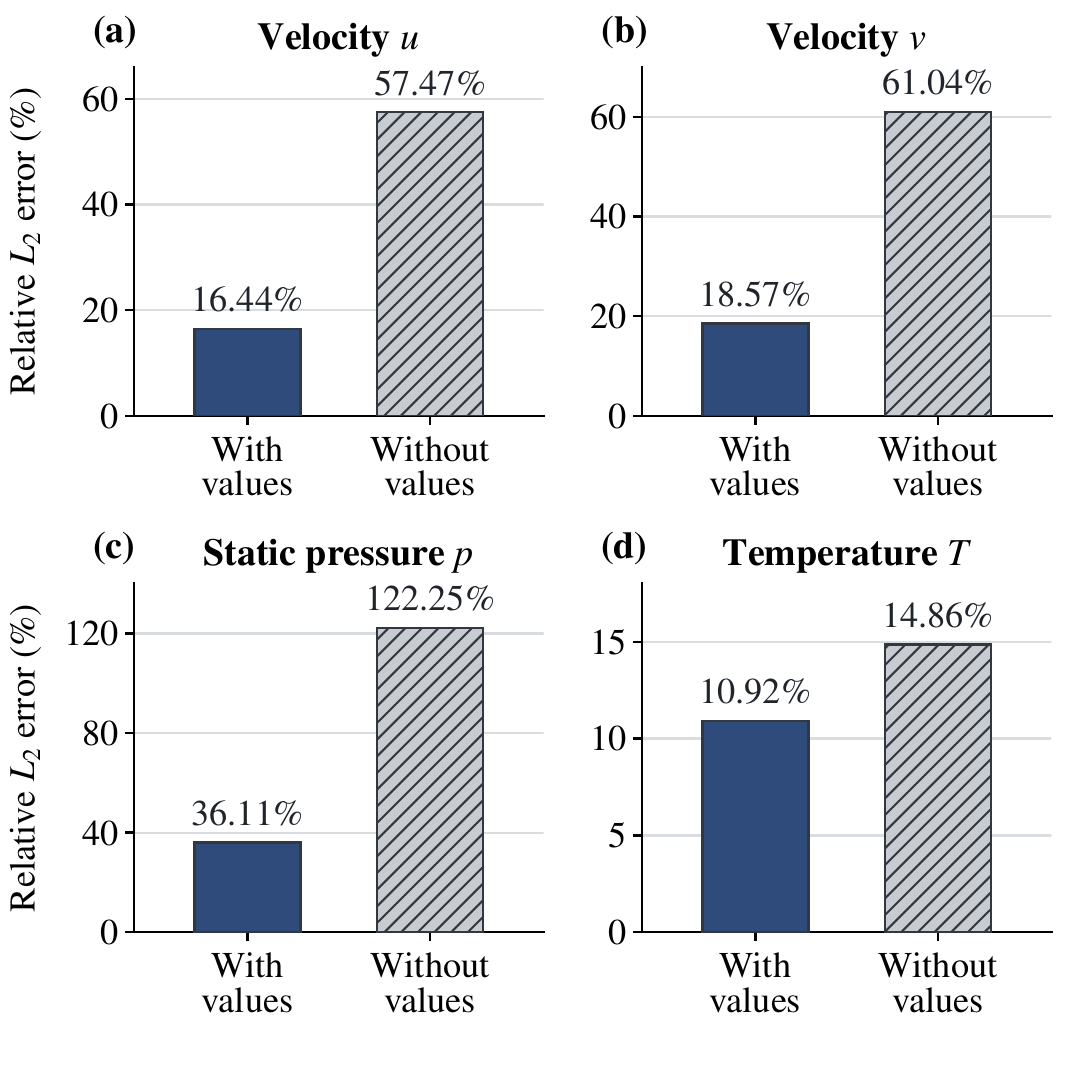}
\caption{\label{fig:ablation}Mean relative $L_2$ errors over 512 SURF snapshots from 66 pipes. G3INR and the model retrained without measured velocities use the same sensor locations (5\% of nodes). Vertical scales differ across panels.}
\end{minipage}
\end{figure*}

\begin{figure*}[!htbp]
\centering
\includegraphics[width=0.82\linewidth,trim=0 0 0 11,clip]{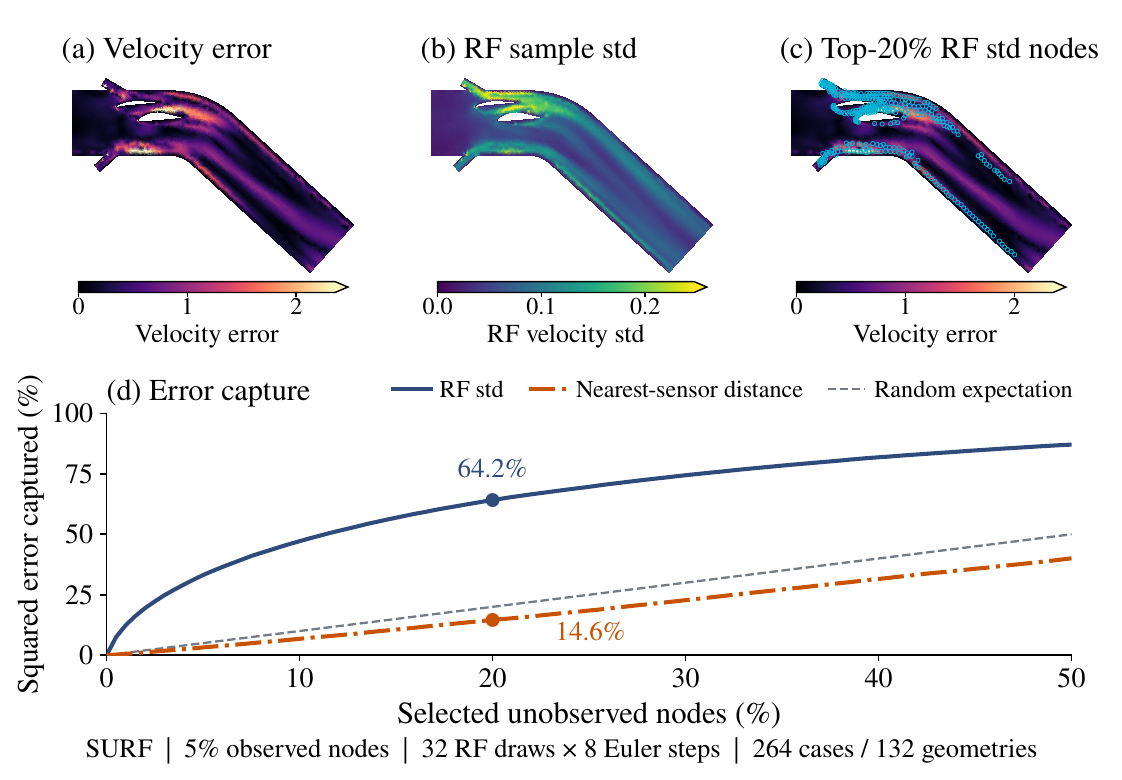}
\caption{\label{fig:surf-risk}Locating large velocity errors in SURF at 5\% sampling. (a) Velocity error magnitude after averaging 32 RF reconstructions. (b) Combined sample standard deviation $s=(s_u^2+s_v^2)^{1/2}$. (c) Circles mark the 20\% of unmeasured nodes with the largest $s$. (d)~Percentage of squared velocity error captured by nodes selected using $s$ or distance to the nearest sensor.}
\end{figure*}

\reprintonly{\clearpage}
\begin{figure*}[!htbp]
\centering
\includegraphics[width=0.68\linewidth]{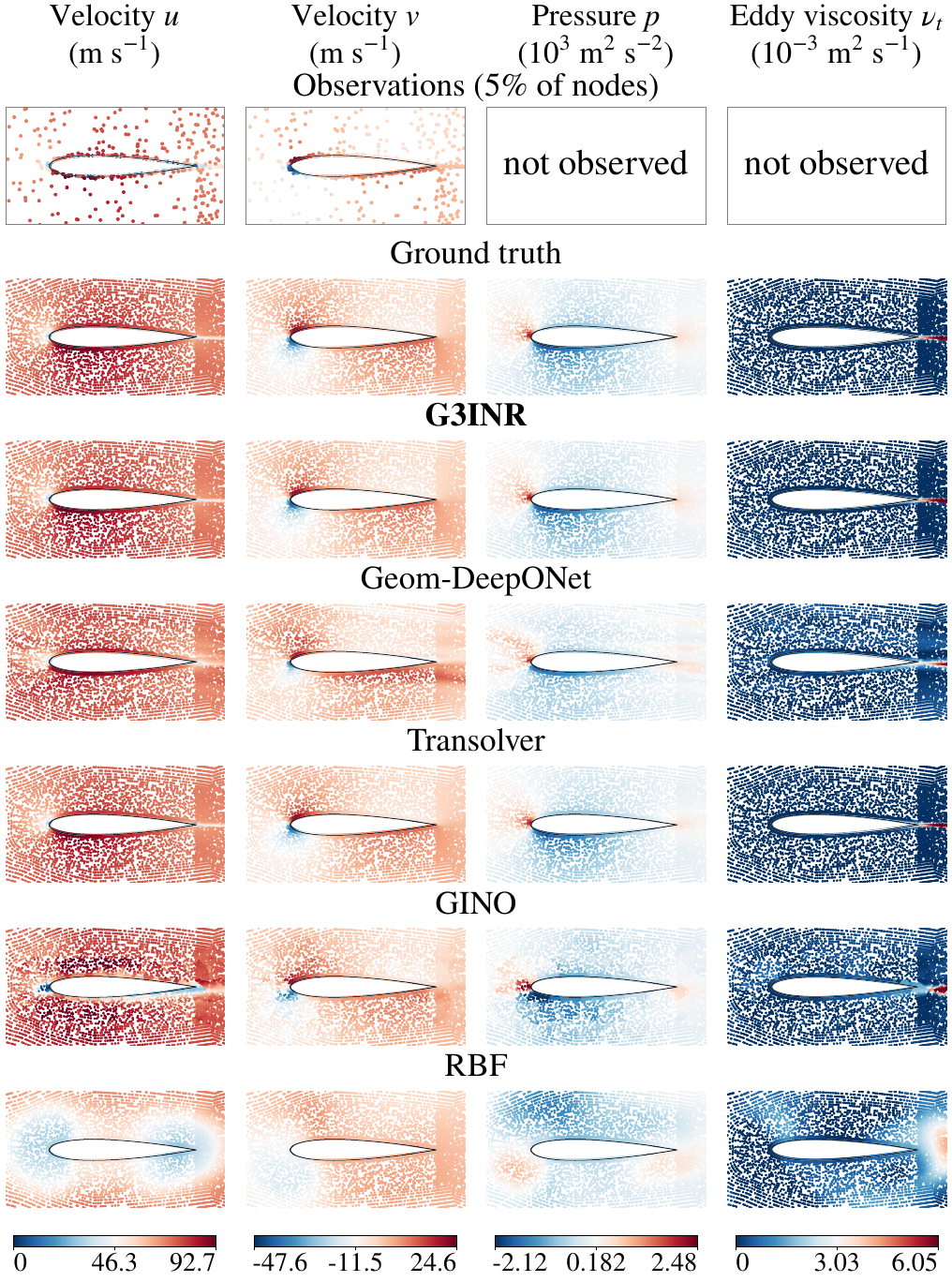}
\caption{\label{fig:wing}AirfRANS case 178 at $U_\infty=72.611$ m/s and $\alpha=-2.163^\circ$ with 5\% velocity sampling. Each column uses a common color scale.}
\end{figure*}
\end{widefloats}

\subsection{Flow around airfoils (AirfRANS)}

AirfRANS covers steady flow past NACA four-digit and five-digit airfoils. We train on both series and test on 200 unseen shapes. From sparse velocity measurements, we infer the pressure difference that contributes to lift. We omit two SURF baselines, MeshGraphNets and PCNO, because our point clouds lack the mesh connectivity they require.

Figure~\ref{fig:wing} shows a nearly symmetric five-digit airfoil at negative incidence. Near the leading edge, the flow accelerates along the lower surface and the kinematic pressure $p$ drops sharply. RBF largely misses this pressure drop and predicts a broad region of low pressure above the airfoil. Both G3INR and Transolver capture the pressure minimum near the leading edge and the gradual increase in pressure along the lower surface towards the trailing edge. In the wake (Fig.~\ref{fig:wake}), G3INR captures the sign change of the transverse velocity $v$. G3INR thus recovers both the leading-edge pressure drop and the narrow band of high $\nu_t$ in the wake of this airfoil. We then compare all five methods at two sampling rates on the 200 test airfoils (Table~\ref{tab:airfrans_reconstruction_1pct_5pct}). G3INR gives the lowest mean error in each field at both rates. Reducing the number of sensors from 1000 (5\% of the 20\,000 nodes) to 200 (1\%) raises its mean error across the four fields only slightly, from 3.97\% to 4.06\%.

\begin{widefloats}
\reprintonly{\clearpage}
\makeatletter
\reprintonly{\@booleanfalse\floats@sw}
\makeatother
\reprintonly{%
  \setlength{\intextsep}{0pt}%
  \newsavebox{\wakecomparison}%
  \begin{lrbox}{\wakecomparison}\begin{minipage}{\linewidth}%
}

\begin{figure*}[!t]
\reprintonly{\setlength{\abovecaptionskip}{5pt}}
\centering
\includegraphics[width=0.68\linewidth]{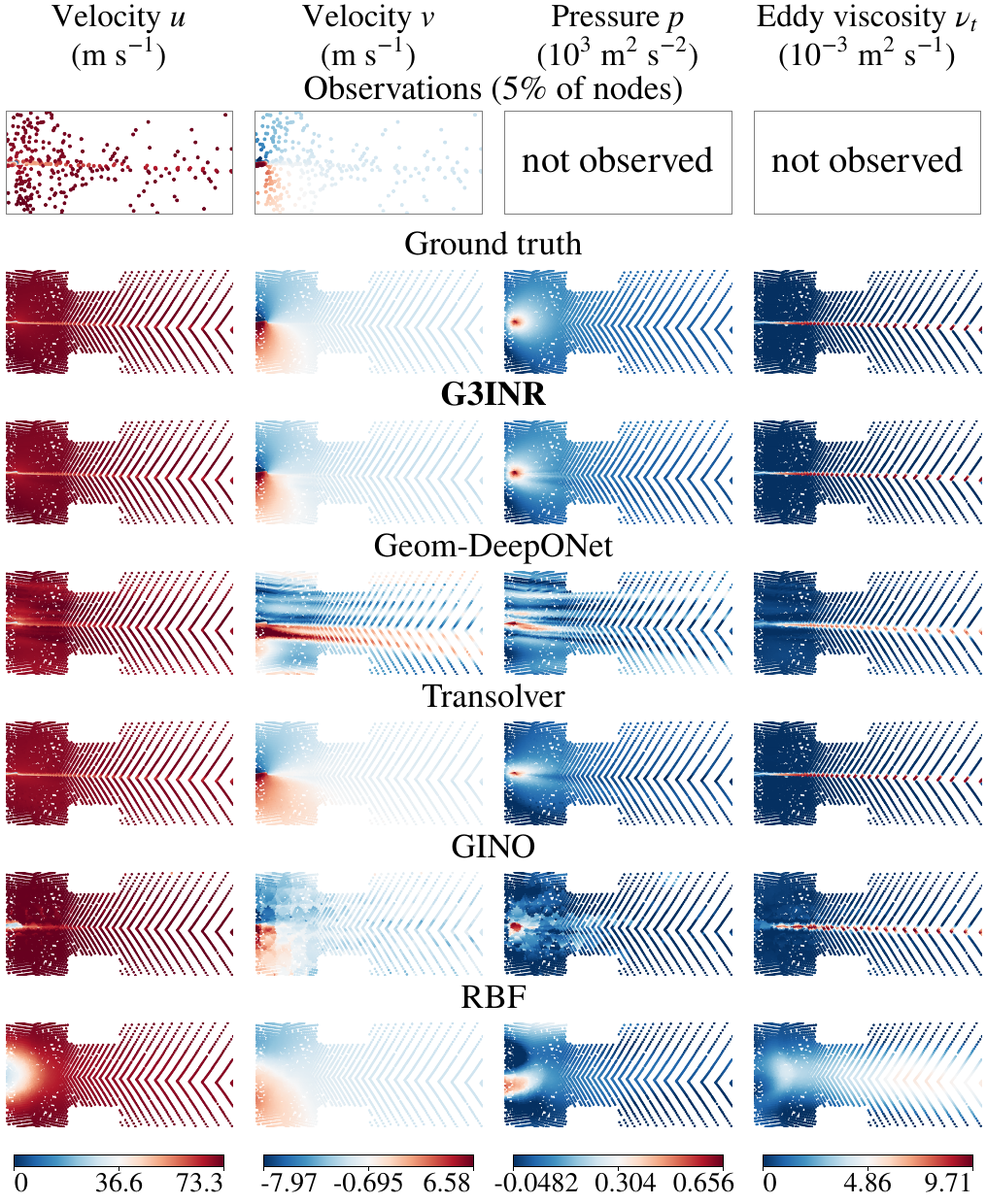}
\caption{\label{fig:wake}Near wake of the airfoil in Fig.~\ref{fig:wing} with the same velocity measurements. Color scales are set by the reference fields in the wake.}
\end{figure*}

\reprintonly{\vspace{8pt}}
\begin{table*}[!htbp]
\centering
\caption{\label{tab:airfrans_reconstruction_1pct_5pct}AirfRANS reconstruction errors at 1\% and 5\% sampling, averaged over 200 unseen airfoils. The last column gives the unweighted mean over the four fields. In the last two rows, we change the velocity inputs at inference without retraining G3INR.}
\begin{ruledtabular}
\begin{tabular}{lrrrrrr}
 & & \multicolumn{5}{c}{Relative $L_2$ error (\%)} \\
\cline{3-7}
Method & Sampling rate & $u$ & $v$ & $p$ & $\nu_t$ & Mean \\
\hline
G3INR & 1\% & 2.31 & 4.23 & 5.20 & 4.49 & 4.06 \\
 & 5\% & 2.25 & 4.15 & 5.04 & 4.43 & 3.97 \\
Geom-DeepONet & 1\% & 15.75 & 50.06 & 38.92 & 48.54 & 38.32 \\
 & 5\% & 15.74 & 49.89 & 38.88 & 50.39 & 38.72 \\
Transolver & 1\% & 6.22 & 9.14 & 9.09 & 9.57 & 8.51 \\
 & 5\% & 5.70 & 8.52 & 9.50 & 8.79 & 8.13 \\
GINO & 1\% & 32.51 & 67.84 & 56.67 & 58.07 & 53.77 \\
 & 5\% & 31.61 & 66.58 & 53.22 & 53.16 & 51.14 \\
RBF & 1\% & 44.35 & 89.01 & 113.03 & 113.97 & 90.09 \\
 & 5\% & 37.73 & 78.50 & 81.56 & 82.76 & 70.14 \\
\hline
G3INR, zeroed velocities & 5\% & 8.16 & 9.37 & 17.25 & 8.15 & 10.73 \\
G3INR, shuffled velocities & 5\% & 7.74 & 8.60 & 15.81 & 8.03 & 10.04 \\
\end{tabular}
\end{ruledtabular}
\end{table*}
\reprintonly{%
  \end{minipage}\end{lrbox}%
  \noindent\makebox[\linewidth][c]{%
    \ifdim\dimexpr\ht\wakecomparison+\dp\wakecomparison\relax>\dimexpr\textheight-14pt\relax
      \resizebox*{!}{\dimexpr\textheight-14pt\relax}{\usebox{\wakecomparison}}%
    \else
      \usebox{\wakecomparison}%
    \fi
  }\par
}
\end{widefloats}

\begingroup
\reprintonly{\setlength{\dbltextfloatsep}{10pt}\setlength{\textfloatsep}{8pt}\setlength{\intextsep}{9pt}}

\begin{widefloats}
\reprintonly{\clearpage}
\begin{figure*}[!htbp]
\reprintonly{\setlength{\abovecaptionskip}{5pt}}
\centering
\includegraphics[width=0.91\linewidth]{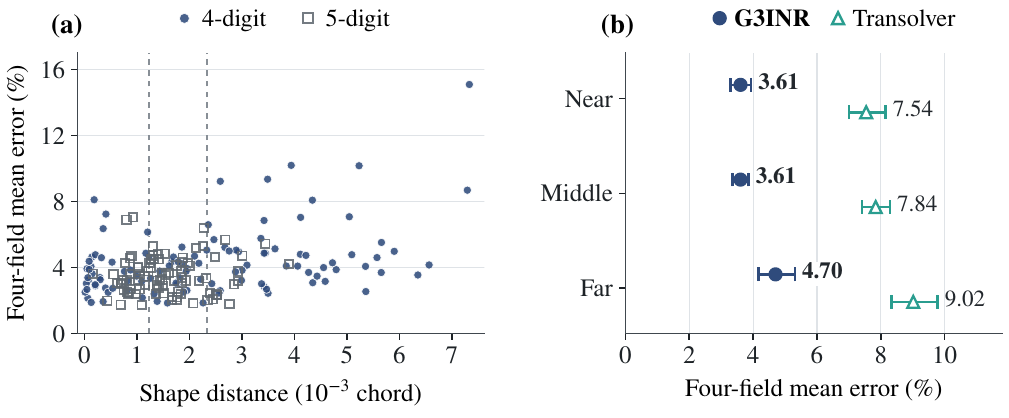}
\caption{\label{fig:air-distance}Mean error across four fields at 5\% sampling. (a) G3INR error versus the difference in shape from the most similar training airfoil. Dashed lines separate groups of 67, 67 and 66 cases. (b) Mean errors with 95\% confidence intervals. Each bootstrap sample contains the same airfoils for both methods.}
\end{figure*}
\end{widefloats}

Figure~\ref{fig:joint-air} in Appendix~\ref{app:joint} shows the joint probability densities for the 200 test airfoils. The close match to the reference densities shows that G3INR preserves the statistical relationships linking speed to pressure and eddy viscosity. In SURF (Fig.~\ref{fig:ablation}), we retrained G3INR without measured velocities. In the two AirfRANS tests (last two rows of Table~\ref{tab:airfrans_reconstruction_1pct_5pct}), we changed the velocity inputs only at inference. We used the same model weights, 1000 sensor locations (5\% sampling) and 16 initial RF samples. First, we set both velocity components to zero at each sensor (after applying the same standardization as in normal inference). The pressure error rose for 188 of the 200 airfoils and increased on average from 5.04\% to 17.25\%. Second, we randomly shuffled the measured $(u,v)$ pairs among sensors once per airfoil. The mean pressure error rose from 5.04\% to 15.81\%. G3INR thus uses both the measured velocities and their locations to infer pressure.

Some test airfoils closely resemble those used for training. Does G3INR reconstruct the flow as accurately when the shapes differ more? For each of the 200 test airfoils, we find the closest match among the 720 training airfoils. To compare two shapes, we measure the vertical gaps between their upper surfaces at the same positions along the chord. We do the same for the lower surfaces. The smaller these gaps, the closer the match (Appendix~\ref{sec:metrics}).

\begin{figure}[!htbp]
\reprintonly{\setlength{\abovecaptionskip}{5pt}}
\centering
\includegraphics[width=0.983\linewidth,trim=13 11 0 10,clip]{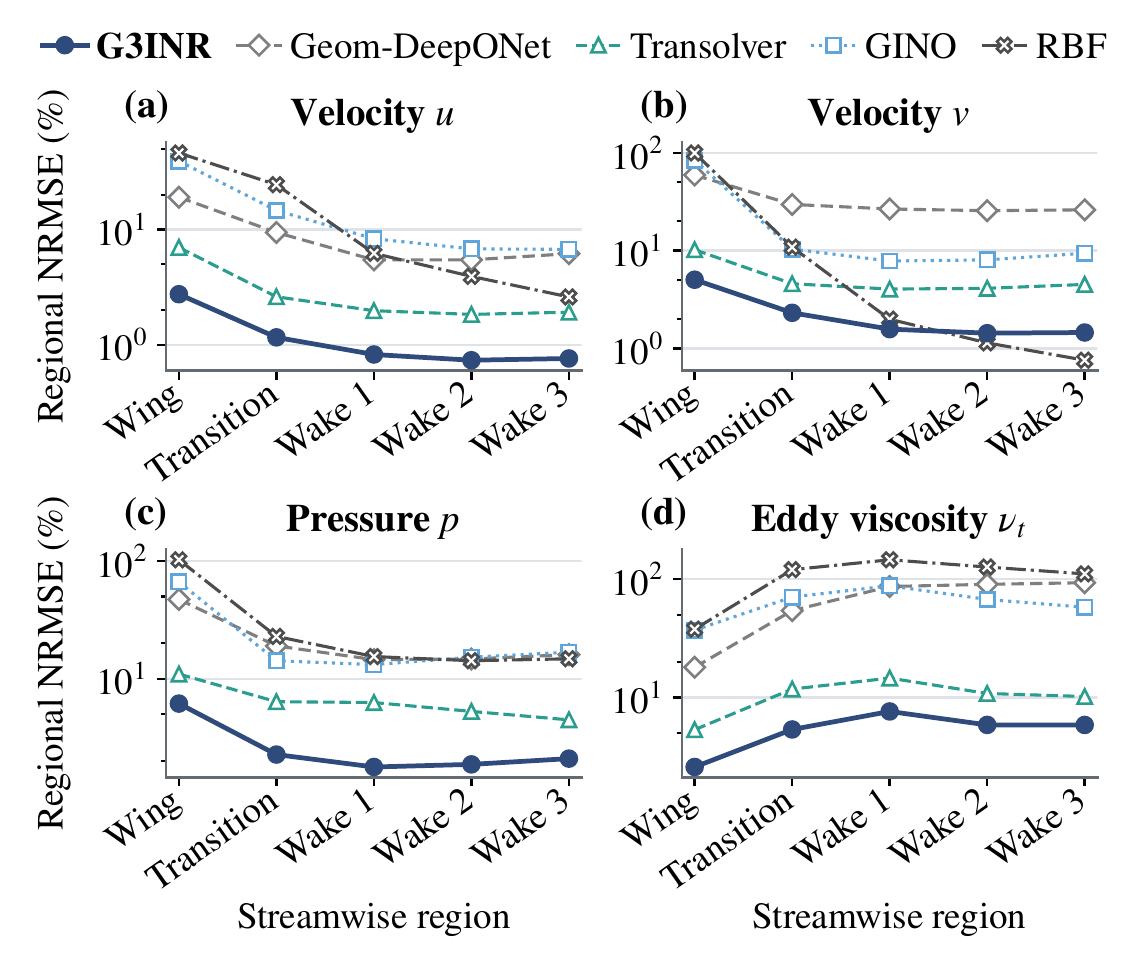}
\caption{\label{fig:regions}Mean regional errors for 200 airfoils at 5\% sampling. The five regions begin at $ x/c=-0.4, 1, 1.5, 2, 3$ and extend to $|y|/c=0.5, 0.5, 0.3, 0.5, 0.7$, respectively. The vertical axes are logarithmic.}
\end{figure}

We use the original velocity measurements at 5\% sampling. Each point in Fig.~\ref{fig:air-distance}(a) represents one test airfoil. Airfoils farther to the right differ more from their closest match in the training set. Some have large errors, but many have errors as small as those on the left. We group the airfoils by this difference [Fig.~\ref{fig:air-distance}(b)]. G3INR's mean error across the four fields is 3.61\% in both the near and middle groups and 4.70\% in the least similar group (far). Most of the increase comes from the four-digit series, which accounts for 51 of the 66 airfoils in the far group. Of the four fields, $\nu_t$ shows the largest increase in mean error, from 3.94\% in the near group to 5.73\% in the far group. Even in this group, G3INR's mean error across the four fields is lower than Transolver's on 65 of the 66 airfoils. Across the two NACA series, G3INR's average error is highest for the group of airfoils that differ most from those used for training. For individual airfoils, however, a larger difference in shape does not always mean a larger error.

\begin{figure*}[!t]
\reprintonly{\setlength{\abovecaptionskip}{5pt}}
\centering
\includegraphics[width=0.84\linewidth,trim=3 10 0 10,clip]{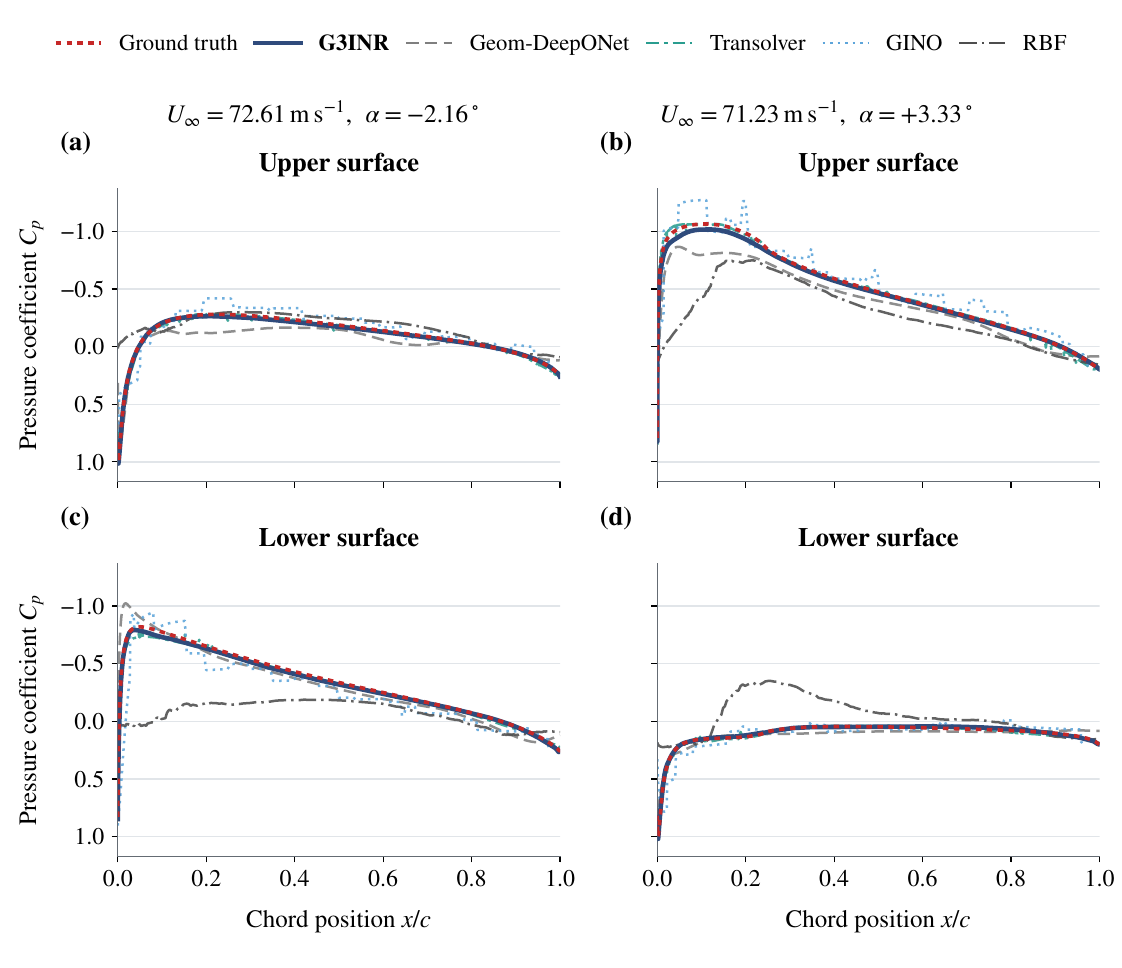}
\caption{\label{fig:cp}Surface pressure coefficient $C_p$ at 5\% velocity sampling for AirfRANS cases 178 (left) and 111 (right). The $C_p$ axes are inverted.}
\end{figure*}

\begin{table*}[!htbp]
\centering
\caption{\label{tab:airfrans_pressure_force_5pct}AirfRANS surface pressure and pressure-induced force errors at 5\% sampling (mean $\pm$ standard deviation over 200 unseen airfoils). The $C_p$ error covers all surface nodes. The last two columns give absolute errors in the lift and drag coefficients computed from pressure alone.}
\begin{ruledtabular}
\begin{tabular}{lccc}
Method & Surface $C_p$ rel. $L_2$ (\%) & $|\Delta C_{L,p}|$ & $|\Delta C_{D,p}|$ \\
\hline
G3INR & 4.07 $\pm$ 2.72 & 0.0144 $\pm$ 0.0131 & 0.0031 $\pm$ 0.0027 \\
Geom-DeepONet & 42.91 $\pm$ 22.63 & 0.1340 $\pm$ 0.1159 & 0.0167 $\pm$ 0.0151 \\
Transolver & 8.30 $\pm$ 4.77 & 0.0193 $\pm$ 0.0156 & 0.0047 $\pm$ 0.0045 \\
GINO & 52.19 $\pm$ 16.97 & 0.1309 $\pm$ 0.1196 & 0.0323 $\pm$ 0.0342 \\
RBF & 74.86 $\pm$ 13.35 & 0.4405 $\pm$ 0.3444 & 0.0481 $\pm$ 0.0524 \\
\end{tabular}
\end{ruledtabular}
\end{table*}

In Fig.~\ref{fig:wake}, the thin band of high $\nu_t$ follows the streamwise velocity deficit. GINO locates this band but predicts large fluctuations along it. To compare the wake reconstructions, we examine the errors in the five regions in Fig.~\ref{fig:regions}. We divide the rms error in each region by the rms of the reference field over all 20\,000 nodes. From the airfoil region to the first wake region, the pressure error decreases and the error in $\nu_t$ increases for all five methods. For G3INR, the pressure error falls from 6.16\% to 1.78\%, while the $\nu_t$ error nearly triples from 2.59\% to 7.63\%. As Figs.~\ref{fig:wing} and~\ref{fig:wake} illustrate, the suction peak is confined to the airfoil, whereas the band of high $\nu_t$ persists downstream. The largest regional errors occur near the airfoil for pressure and in the wake for $\nu_t$. G3INR gives the lowest mean errors in both pressure and eddy viscosity in all five regions [Fig.~\ref{fig:regions}(c,d)]. In the first wake region, G3INR's errors are less than a third of Transolver's for pressure and about half for eddy viscosity.

The airfoil region in Fig.~\ref{fig:regions}(c) includes the surrounding flow. To calculate lift and drag due to pressure, we need the pressure on the surface itself. Figure~\ref{fig:cp} shows the surface pressure coefficient $C_p$ for two airfoils. Figures~\ref{fig:wing-b} and~\ref{fig:wake-b} in Appendix~\ref{app:examples} show the flow around the second airfoil and in its wake. At negative incidence [Fig.~\ref{fig:cp}(c)], the suction peak lies on the lower surface, where RBF misses it almost entirely. At positive incidence [Fig.~\ref{fig:cp}(b)], the peak lies on the upper surface. Both G3INR and Transolver capture the peak and the gradual pressure rise toward the trailing edge. The difference is clearer across all 200 test airfoils (Table~\ref{tab:airfrans_pressure_force_5pct}). G3INR's mean relative error in $C_p$ is about half that of Transolver (4.07\% versus 8.30\%). Does this also halve the errors in the pressure forces? We integrate the surface pressure to obtain its contributions to the lift and drag coefficients, $C_{L,p}$ and $C_{D,p}$ [Eq.~(\ref{eq:loads})]. When calculating lift and drag, pressure errors on different parts of the airfoil can partly offset each other. G3INR gives the lowest mean absolute errors, about a quarter below Transolver's for $C_{L,p}$ and a third below for $C_{D,p}$.

\endgroup

\begin{widefloats}
\reprintonly{\clearpage}
\begin{figure*}[!htbp]
\centering
\includegraphics[width=0.72\linewidth]{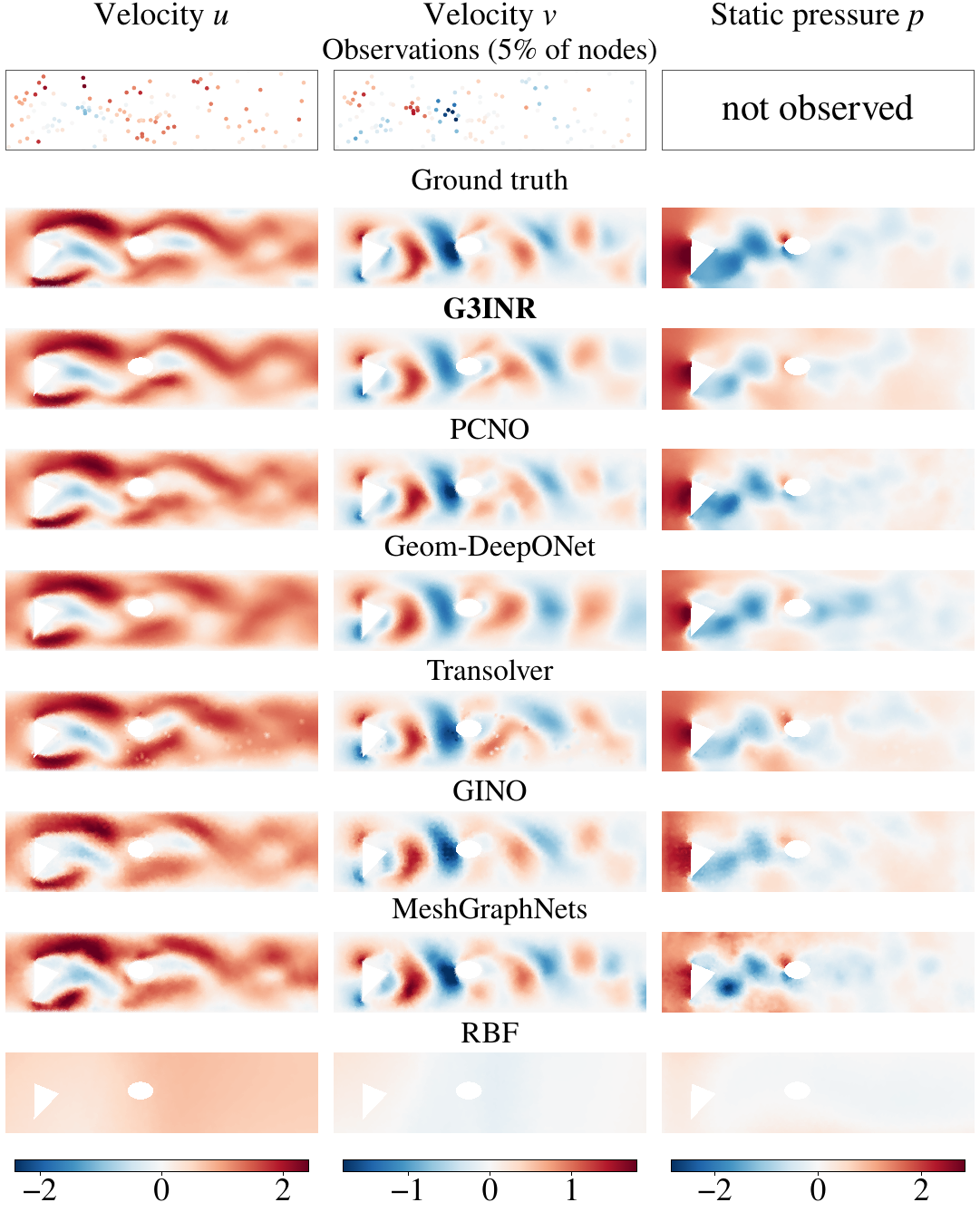}
\caption{\label{fig:pair}ObstacleFlow geometry 30 at time index 188 with 5\% velocity sampling. Each column uses a common color scale.}
\end{figure*}
\end{widefloats}

\subsection{Channel flow past obstacles (ObstacleFlow)}\label{sec:risk}

In ObstacleFlow, the channel dimensions are fixed, but the number of obstacles and their shapes, sizes, and positions vary by case. Each channel contains one or two obstacles, which may be triangular, elliptical, or rectangular. We test how well G3INR generalizes to new obstacle configurations. For each of the 43 configurations excluded from the training set, we reconstruct velocity and pressure throughout the channel from sparse velocity measurements at a single instant.

Figure~\ref{fig:single} in Appendix~\ref{app:examples} shows the wake behind a single rectangular obstacle. Figure~\ref{fig:pair} shows the flow when an ellipse lies in the wake of a triangle. We compare G3INR with the same six methods as in SURF. All seven methods use the velocities measured at the same 129 nodes (5\% of the mesh). In the reference solution, the flow accelerates on either side of the triangle and slows in its wake. Between the obstacles, the transverse velocity $v$ changes sign as the flow turns upwards behind the triangle and then downwards just ahead of the ellipse. The pressure reaches a local maximum on the upstream face of the ellipse. Farther downstream, successive regions of positive and negative $v$ show how the wake bends towards the upper and lower walls. RBF barely resolves these regions. In the gap, G3INR, PCNO and Transolver all capture the change of sign in $v$. G3INR locates the downward flow just ahead of the ellipse but underestimates both its speed and the local pressure peak.

\fullpagebreak

\begin{figure}[!htbp]
\reprintonly{\setlength{\abovecaptionskip}{5pt}}
\centering
\includegraphics[width=0.983\linewidth]{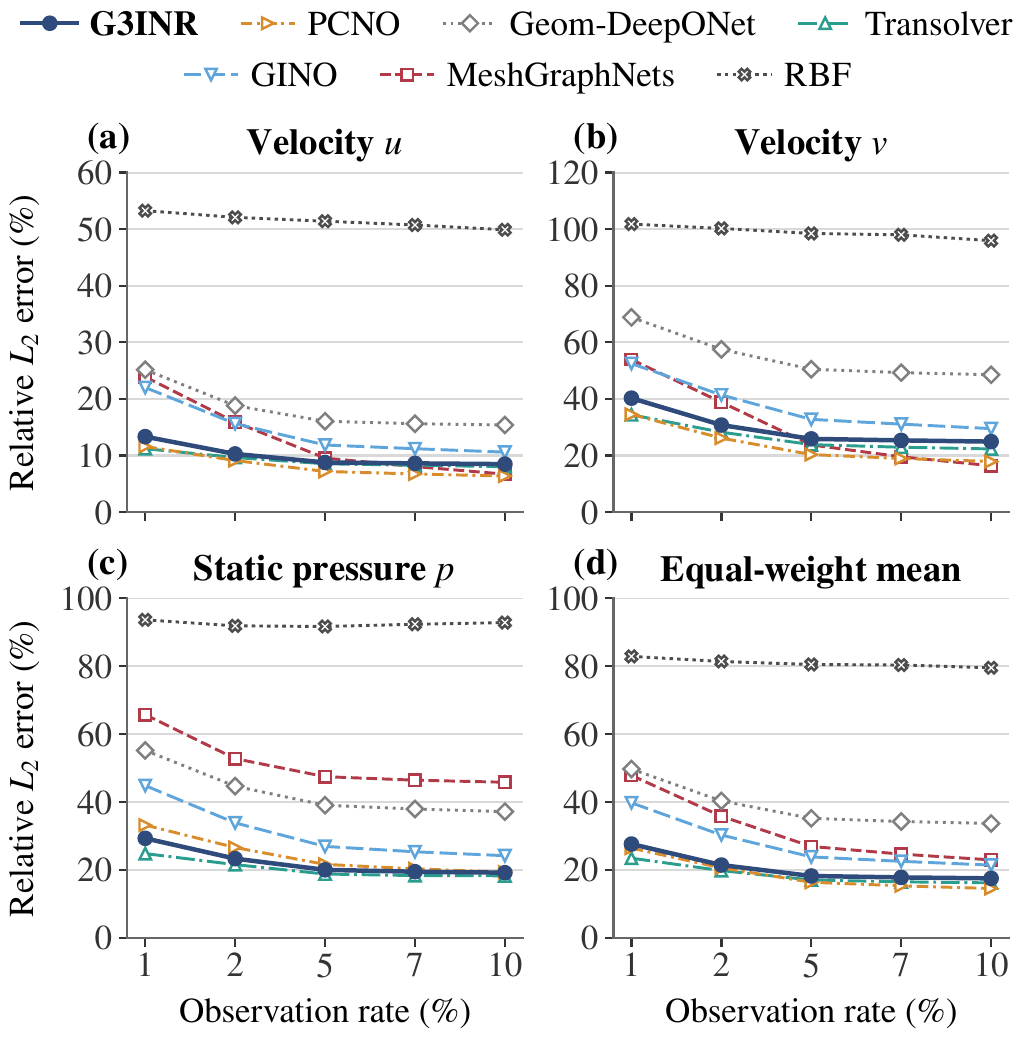}
\caption{\label{fig:obs-rate}Mean relative $L_2$ errors over 516 ObstacleFlow snapshots. Panel (d) weights $u$, $v$ and $p$ equally. The horizontal axis shows the five sampling rates at equal intervals.}
\end{figure}

Figure~\ref{fig:obs-rate} shows mean errors over all 43 test configurations (12 snapshots each). At 5\%, 7\% and 10\% sampling, G3INR, PCNO and Transolver give similar errors in $u$ and $p$ (Table~\ref{tab:obs-rates}). MeshGraphNets gives a similar error in $u$, but its pressure error is more than twice that of any of the three. Geom-DeepONet and RBF have much larger errors in both fields. G3INR's largest relative error is in $v$. It falls from 40.26\% to 25.86\% as sampling increases from 1\% to 5\%, then by less than one percentage point from 5\% to 10\%.

To test how measurement noise affects G3INR on ObstacleFlow, we kept the sensors fixed at 5\% sampling and added Gaussian noise to both measured velocity components at inference [Eq.~(\ref{eq:noise}) in Appendix~\ref{app:noise}]. With 5\% noise, the mean relative error rose by less than 0.4 percentage points in each field (Table~\ref{tab:noise}). Even at 10\% noise, the increase over the noise-free case was less than two percentage points for each field (0.54 for $u$, 1.52 for $v$ and 1.71 for $p$). These results indicate that G3INR is robust to the Gaussian measurement noise levels tested on ObstacleFlow.

Can we locate large pressure errors without measuring pressure? As in Fig.~\ref{fig:surf-risk}, we took two snapshots per geometry. For each of the 86 snapshots, we generated 32 RF reconstructions from the same velocities measured at 5\% of the nodes. We computed the mean and sample standard deviation $s_p$ of pressure at each node. In Fig.~\ref{fig:obs-risk}(a--c), both the pressure error and $s_p$ are large near the single obstacle, but their peaks do not always coincide in the wake. In each snapshot we selected the 20\% of unmeasured nodes with the largest $s_p$ and, separately, the 20\% farthest from the nearest sensor. For each set we divided the sum of squared pressure errors at the selected nodes by the sum over all unmeasured nodes [Eq.~(\ref{eq:capture})]. On average, the nodes selected by $s_p$ captured 57.0\% of the total squared pressure error, compared with only 11.1\% for those selected by distance [Fig.~\ref{fig:obs-risk}(d)]. These results indicate that $s_p$ better guides large pressure errors than the distance to the nearest sensor. The sample standard deviation $s_p$ across the 32 RF reconstructions also helps locate large errors in the pressure field that G3INR predicts directly from the same velocity measurements without using RF (Appendix~\ref{app:rates}).

\begin{widefloats}
\begingroup
\makeatletter
\reprintonly{\setlength{\intextsep}{6pt}\@booleanfalse\floats@sw}
\makeatother
\begin{figure*}[!htbp]
\reprintonly{\setlength{\abovecaptionskip}{5pt}}
\begin{minipage}{\linewidth}
\centering
\includegraphics[width=0.889\linewidth,trim=0 0 0 29,clip]{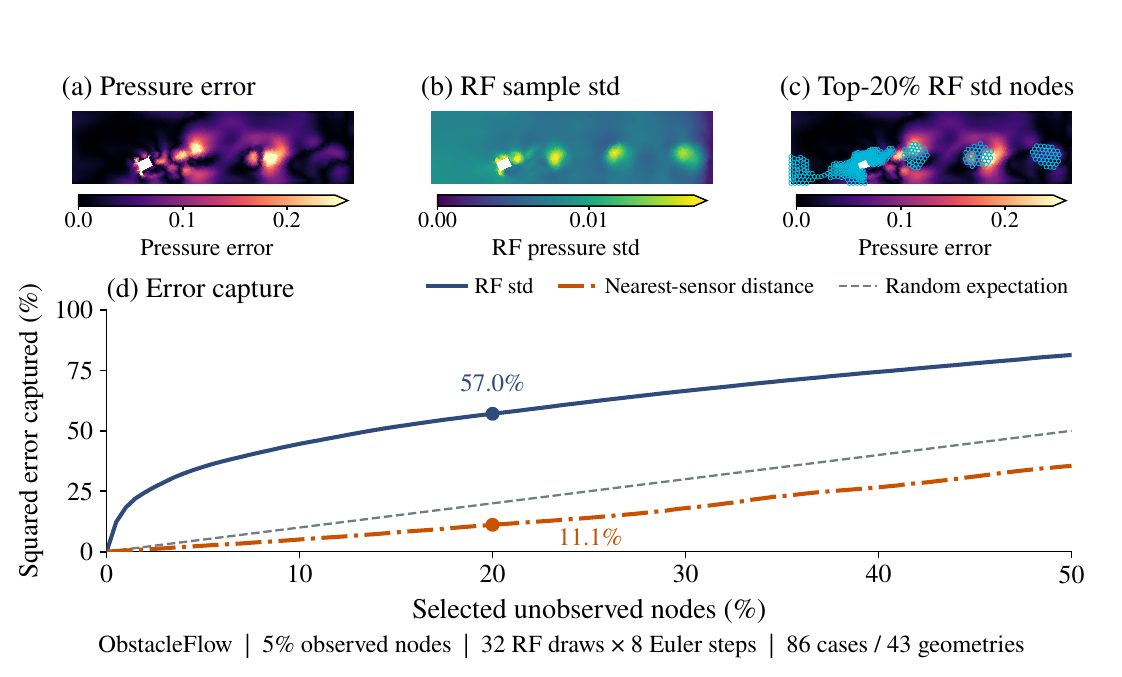}
\caption{\label{fig:obs-risk}Pressure reconstruction in ObstacleFlow at 5\% sampling. (a) Absolute error in the mean of 32 reconstructions. (b) Sample standard deviation $s_p$. (c) Circles mark the 20\% of unmeasured nodes with the largest $s_p$. (d) Percentage of squared pressure error captured using $s_p$ or distance to the nearest sensor. The dashed line gives the expected value for random selection.}
\end{minipage}
\end{figure*}
\endgroup
\end{widefloats}

\begin{widefloats}
\reprintonly{\clearpage}
\begin{figure*}[!htbp]
\centering
\includegraphics[width=0.947\linewidth]{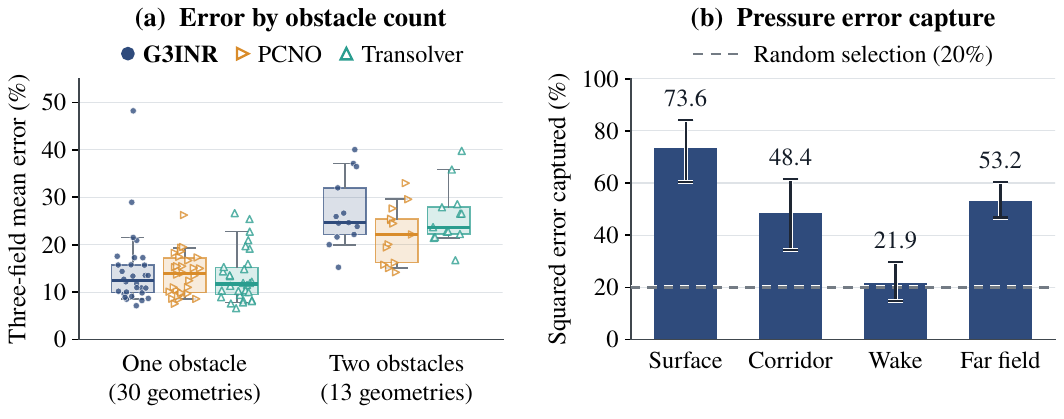}
\caption{\label{fig:interaction}ObstacleFlow at 5\% sampling. (a) Each box spans the middle half of the errors. The line inside marks the median. The whiskers span all but a few points at each end. (b) Error bars give 95\% confidence intervals for the regional means, obtained by resampling the 13 obstacle pairs.}
\end{figure*}
\end{widefloats}

The averages in Figs.~\ref{fig:obs-rate} and \ref{fig:obs-risk}(d) combine cases with one and two obstacles. In Fig.~\ref{fig:interaction}, we examine whether the flow past two obstacles is harder to reconstruct and whether $s_p$ locates large pressure errors equally well on the obstacle surfaces and in the wake. Each point in panel~(a) represents one configuration. Its height gives the relative $L_2$ error averaged over 12 snapshots and the three fields $u$, $v$ and $p$. The highest blue point on the right corresponds to the triangle and ellipse in Fig.~\ref{fig:pair}. Of the 13 test configurations with two obstacles, this one has the highest mean reconstruction error for G3INR. All three methods give larger mean errors for the 13 obstacle pairs than for the 30 single obstacles. G3INR's mean error rises from 14.44\% to 26.95\%, with the largest increase in $v$ (17.55 percentage points). For Fig.~\ref{fig:interaction}(b), we used the 26 snapshots of the 13 obstacle pairs from Fig.~\ref{fig:obs-risk}(d). In each snapshot, we selected the 20\% of unmeasured nodes with the largest $s_p$ across the entire channel. The bars show how much of the squared pressure error these same nodes captured in each region [Eq.~(\ref{eq:capture}) and Appendix~\ref{sec:metrics}]. On average, they captured 73.6\% on the obstacle surfaces, about half in the gap (corridor) and in the far field, but just 21.9\% in the wake. Only the wake error bar crosses the gray dashed line at 20\%, the value expected for random selection. Thus $s_p$ helps most on the obstacle surfaces and does little better than random selection in the wake.

\subsection{Mixed convection in a lid-driven cavity (FlowBench)}

In FlowBench, the moving lid and heating from below drive the flow in a square cavity. The central obstacle diverts the fluid carrying heat away from the bottom wall. We measure $u$ and $v$ in 5\% of the fluid cells to test whether G3INR can recover the circulation and infer pressure and temperature for obstacle shapes excluded from training.

\begin{widefloats}
\reprintonly{\clearpage}
\reprintonly{\setlength{\textfloatsep}{6pt}}

\begin{figure*}[!htbp]
\reprintonly{\setlength{\abovecaptionskip}{5pt}}
\centering
\includegraphics[width=\linewidth]{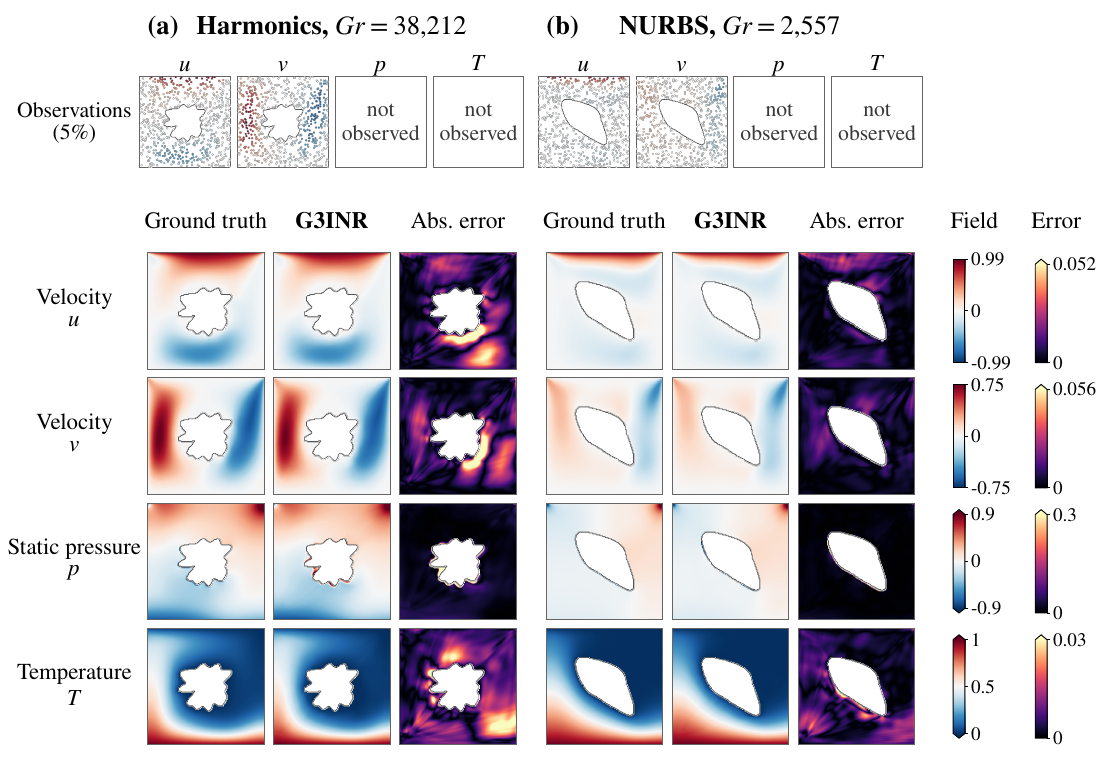}
\caption{\label{fig:cavity}FlowBench reconstructions for two unseen obstacle shapes. Each pressure field has zero mean over the fluid cells.}
\end{figure*}
\end{widefloats}

In Fig.~\ref{fig:cavity}(a), the warm layer is thin beneath the lobed obstacle. The flow carries warm fluid to the left and then up the wall, almost to the lid. In Fig.~\ref{fig:cavity}(b), the upward flow is much weaker. The warm layer forms a wedge beneath the inclined obstacle, thick in the lower left corner and thin near the right wall. G3INR captures the circulation and the shape of the warm layer in both cases. It also reproduces the high pressure in the upper right corner, but the largest pressure errors occur along the obstacle boundary.

The two flows in Fig.~\ref{fig:cavity} differ in both obstacle shape and Grashof number $\Gr$. At fixed Reynolds number, a larger $\Gr$ indicates a stronger influence of buoyancy relative to the motion of the lid. To see whether pressure is consistently harder to infer than temperature, we group the 224 test cases on 27 unseen geometries by $\Gr$ (Fig.~\ref{fig:gr}). In all three groups, the median relative error is below 9\% for each velocity component and below 3\% for temperature. The median pressure error in the lowest $\Gr$ range is about twice that in the highest range (55.04\% versus 27.24\%). The groups also differ in obstacle shape. In the lowest $\Gr$ range, pressure differences between points in the cavity are generally smaller. The relative error can therefore be larger even when the absolute error is the same. In every group, the median relative error is lowest for temperature and highest for pressure.

\begingroup
\makeatletter
\reprintonly{\setlength{\intextsep}{4pt}\@booleanfalse\floats@sw}
\makeatother
\begin{figure}[!htbp]
\reprintonly{\setlength{\abovecaptionskip}{5pt}}
\begin{minipage}{\linewidth}
\centering
\includegraphics[width=0.983\linewidth,trim=0 12 0 18,clip]{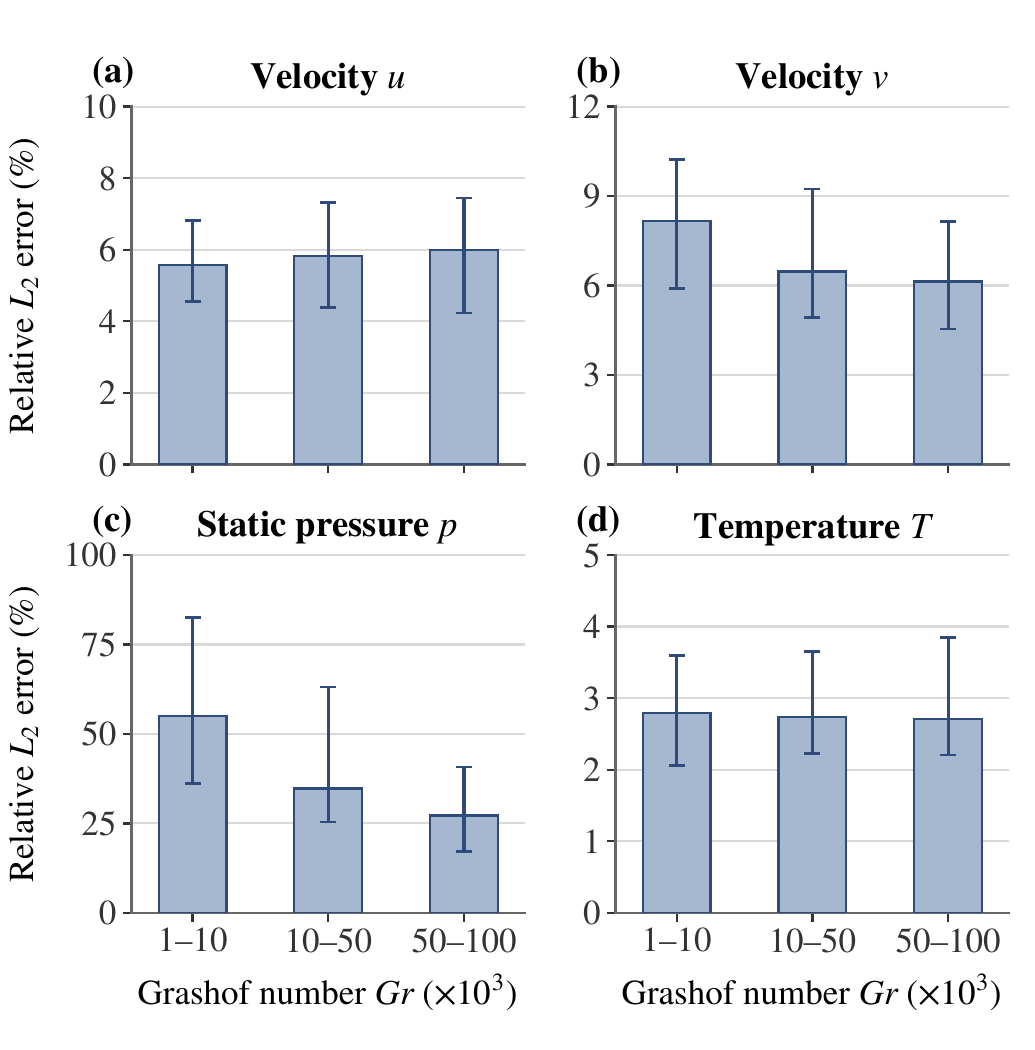}
\caption{\label{fig:gr}FlowBench errors grouped by $\Gr$ (120, 57 and 47 cases from left to right). Columns show median errors. In each group, about 25\% of the errors fall below the lower end of the error bar and 25\% above the upper end.}
\end{minipage}
\end{figure}
\endgroup

\begin{widefloats}
\reprintonly{\clearpage}
\begin{figure*}[!htbp]
\centering
\includegraphics[width=\linewidth]{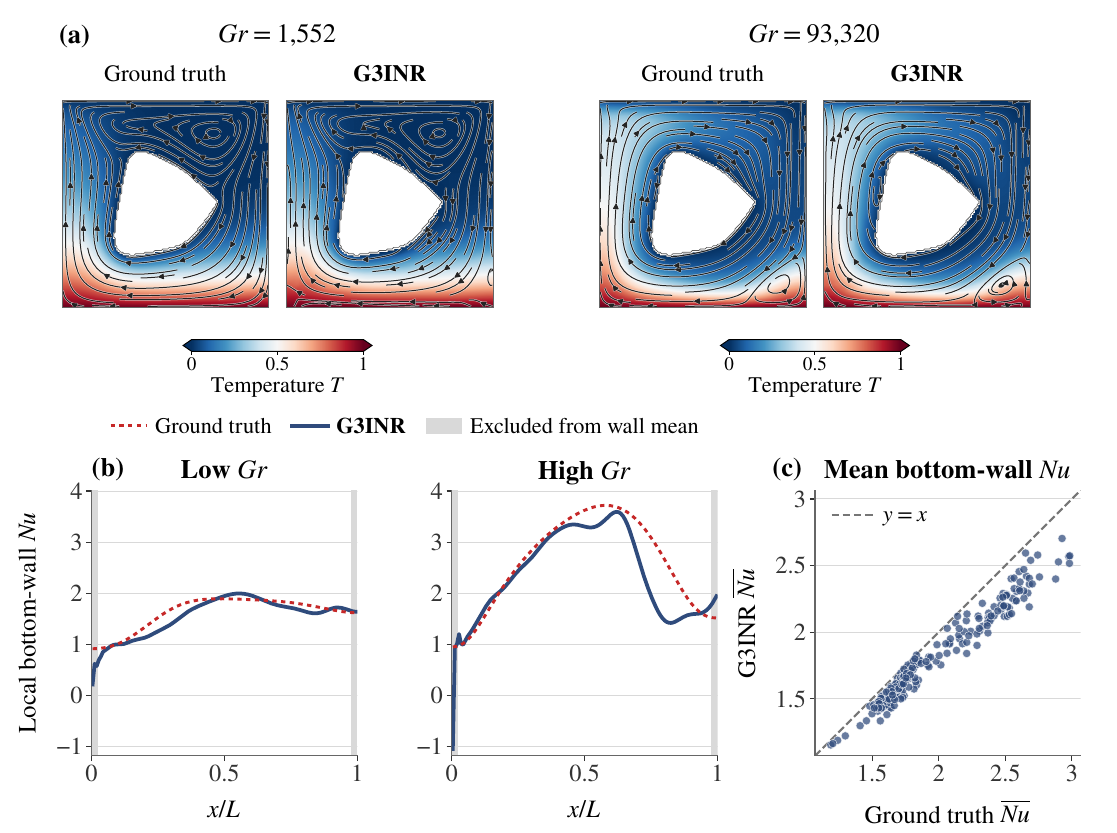}
\caption{\label{fig:nu}Heat transfer at the bottom wall. (a) Temperature and streamlines. (b) Local Nusselt number $\Nu$. (c) Wall-averaged Nusselt number for all 224 cases, excluding the shaded regions in (b). The dashed line marks exact agreement.}
\end{figure*}
\end{widefloats}

Do the small temperature errors in Fig.~\ref{fig:gr}(d) also imply small errors in heat transfer at the bottom wall? The heat flux depends on how rapidly the temperature falls with distance from the wall. We therefore examine how well G3INR resolves the layer of warm fluid next to the wall as $\Gr$ increases. Figure~\ref{fig:nu}(a) compares two flows around the same NURBS obstacle. We measure both velocity components at the same 680 randomly selected locations in the two flows. At $\Gr=1552$, the main circulation extends beneath the obstacle and turns upwards along the left wall. At $\Gr=93\,320$, a small recirculation cell appears in the lower-right corner, and the warm layer beneath the obstacle becomes thinner. G3INR captures both changes, with a relative temperature error below 2\% in each case.

To compare the local heat fluxes, we estimate the temperature gradient at the wall from the cell averages in the first three rows [Eq.~(\ref{eq:nu})]. Figure~\ref{fig:nu}(b) shows the resulting local Nusselt number $\Nu$. In the reference solution, the peak nearly doubles and shifts to the right as $\Gr$ increases. G3INR captures this shift, but at the higher $\Gr$, the reconstructed $\Nu$ falls too rapidly beyond the peak. Despite the small temperature error, G3INR underestimates heat transfer over much of the wall to the right of the peak. To determine whether G3INR also underestimates the average heat transfer at the bottom wall for other obstacle shapes, we examine all 224 test cases. Every point in Fig.~\ref{fig:nu}(c) lies below the diagonal, so G3INR underestimates the wall-averaged Nusselt number in every case. The mean absolute relative error is 8.05\%. G3INR captures the variation in heat transfer across different cases but consistently underestimates the wall-averaged Nusselt number.

\fullpagebreak
\section{Conclusions}\label{sec:conclusions}

Given the geometry and flow conditions, G3INR reconstructs multiple fields from sparse measurements of both velocity components at a single instant. It uses cross-attention to relate the measured velocities to the geometry around each sensor and a shared decoder to predict all fields. We trained G3INR separately on each dataset. Across all four datasets, G3INR recovered the main flow structures and inferred other unmeasured physical fields from sparse velocity measurements in geometries unseen during training.

In the unsteady pipe flows of SURF, G3INR reconstructed velocity, pressure, and temperature for new combinations of pipe bends, side inlets, and heated bodies. In AirfRANS, we tested G3INR on steady flow past NACA airfoils whose shapes were excluded from training. From sparse velocity measurements, G3INR recovered the velocity field around these airfoils and inferred both pressure and turbulent kinematic viscosity. In ObstacleFlow, G3INR reconstructed velocity and pressure throughout the channel as the number, shape and position of the obstacles varied. For mixed convection in a lid-driven cavity (\mbox{FlowBench}), G3INR recovered the circulation around obstacles of previously unseen shapes. From the measured velocities, it inferred temperature more accurately than pressure. Conditional rectified flow (RF) allows G3INR to generate multiple reconstructions from the same sparse velocity measurements. The sample standard deviation across reconstructions helped locate large velocity errors in pipes and large pressure errors in channels without using the reference fields.


\reprintonly{\newpage}
\section*{Acknowledgments}
We wish to acknowledge the support of the National Key Research and Development Program of China (2022YFF0504500). 

\section*{Author Declarations}
\subsection*{Conflict of Interest}
The authors have no conflicts to disclose.
\subsection*{Author Contributions}
\noindent\textbf{Jiawei Wu}\\*
Conceptualization, Methodology, Software (lead), Data curation (lead),
Formal analysis (lead), Validation (lead), Visualization (lead),
Writing -- original draft (lead), Writing -- review \& editing (equal).

\medskip
\noindent\textbf{Wang Han}\\*
Conceptualization, Methodology, Supervision (lead),
Resources (lead), Funding acquisition (lead), Writing -- review \& editing (equal).

\medskip
\noindent\textbf{Lijun Yang}\\*
Conceptualization (supporting), Supervision (supporting),
Project administration (lead).

\section*{Data and code availability}
The \href{https://huggingface.co/datasets/SURF-FluidSimulation/FluidSimulation/tree/main}{Topo subset of SURF}~\cite{surf} and the \href{https://huggingface.co/datasets/BGLab/FlowBench/tree/main/LDC_NSHT_2D_constant-Re/128x128}{FlowBench cavity data}~\cite{flowbench} are available on Hugging Face. We sampled 20\,000 points per airfoil from the \href{https://airfrans.readthedocs.io/en/latest/notes/dataset.html}{preprocessed AirfRANS dataset}~\cite{airfrans}. For ObstacleFlow, we generated the trajectories using FEniCS on the \href{https://github.com/codebro634/modulus/tree/main/data_generation/meshes/mixed_all}{mixed obstacle meshes} of Schm\"ocker et~al.~\cite{obstacle} Their \href{https://github.com/codebro634/modulus/tree/main/data_generation}{simulation scripts} are available on GitHub. Appendix~\ref{app:protocols} describes how we divided the data and selected the measurement locations.

We will publicly release the G3INR code upon acceptance of this article.

\clearpage
\appendix
\section{Additional reconstruction examples}\label{app:examples}

To see how well G3INR reconstructs both velocity and the unmeasured fields when the geometry changes, we consider a second pipe, a second airfoil and a channel with a single obstacle. We use the same trained models as in Section~\ref{sec:results} and measure $u$ and $v$ at 5\% of the nodes.

We compare the bent pipe in Fig.~\ref{fig:bend} with the nearly straight pipe in Fig.~\ref{fig:straight}. For both snapshots, we chose the sensor locations independently of those used in Fig.~\ref{fig:surf-rate}. In the bend, the flow turns downwards across the full width of the pipe. In the nearly straight pipe, most of the transverse motion occurs near the side inlets and the heated cylinder and airfoil. G3INR captures the downward jet from the upper inlet, the low pressure at the inlet and the hot layer along the airfoil. It underestimates the upward velocity near the leading edge of the airfoil and the temperature at the cylinder surface. The root-mean-square error in $v$ is nearly the same in the two snapshots. The transverse motion is weaker in the nearly straight pipe, so the relative $L_2$ error is larger there (36.51\% compared with 13.75\% in the bent pipe).

\begin{widefloats}
\begin{figure*}[!htbp]
\centering
\includegraphics[width=\linewidth]{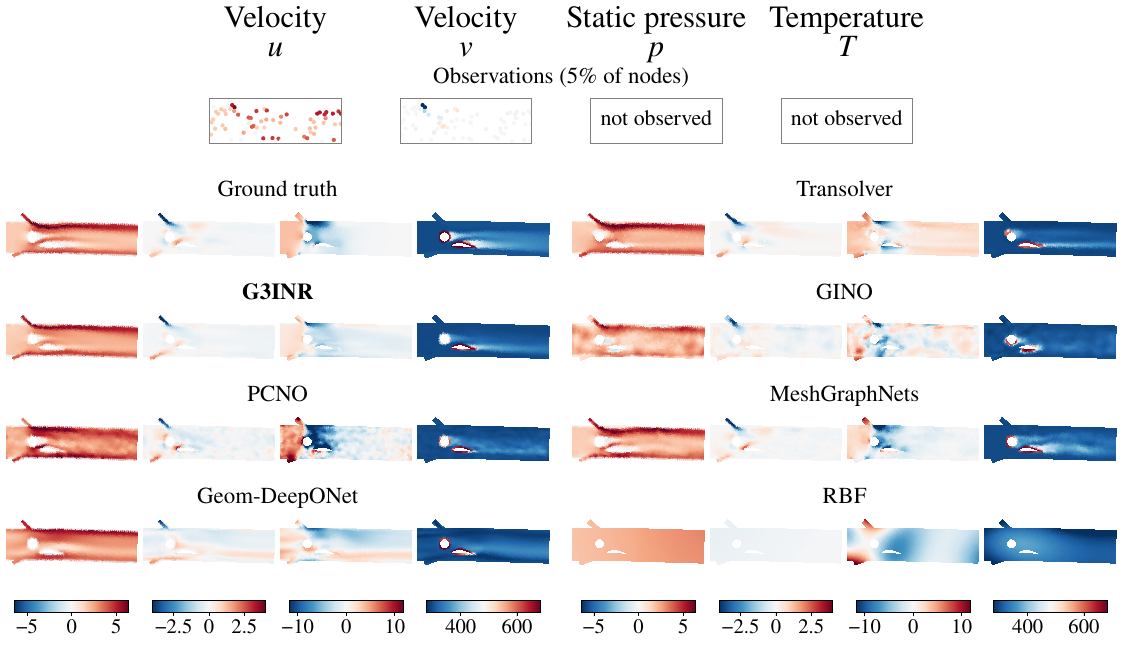}
\caption{\label{fig:straight}Nearly straight SURF pipe dp962 at time index 90 with 70 velocity sensors.}
\end{figure*}

\reprintonly{\clearpage}
\begin{figure*}[!htbp]
\centering
\includegraphics[width=0.841\linewidth]{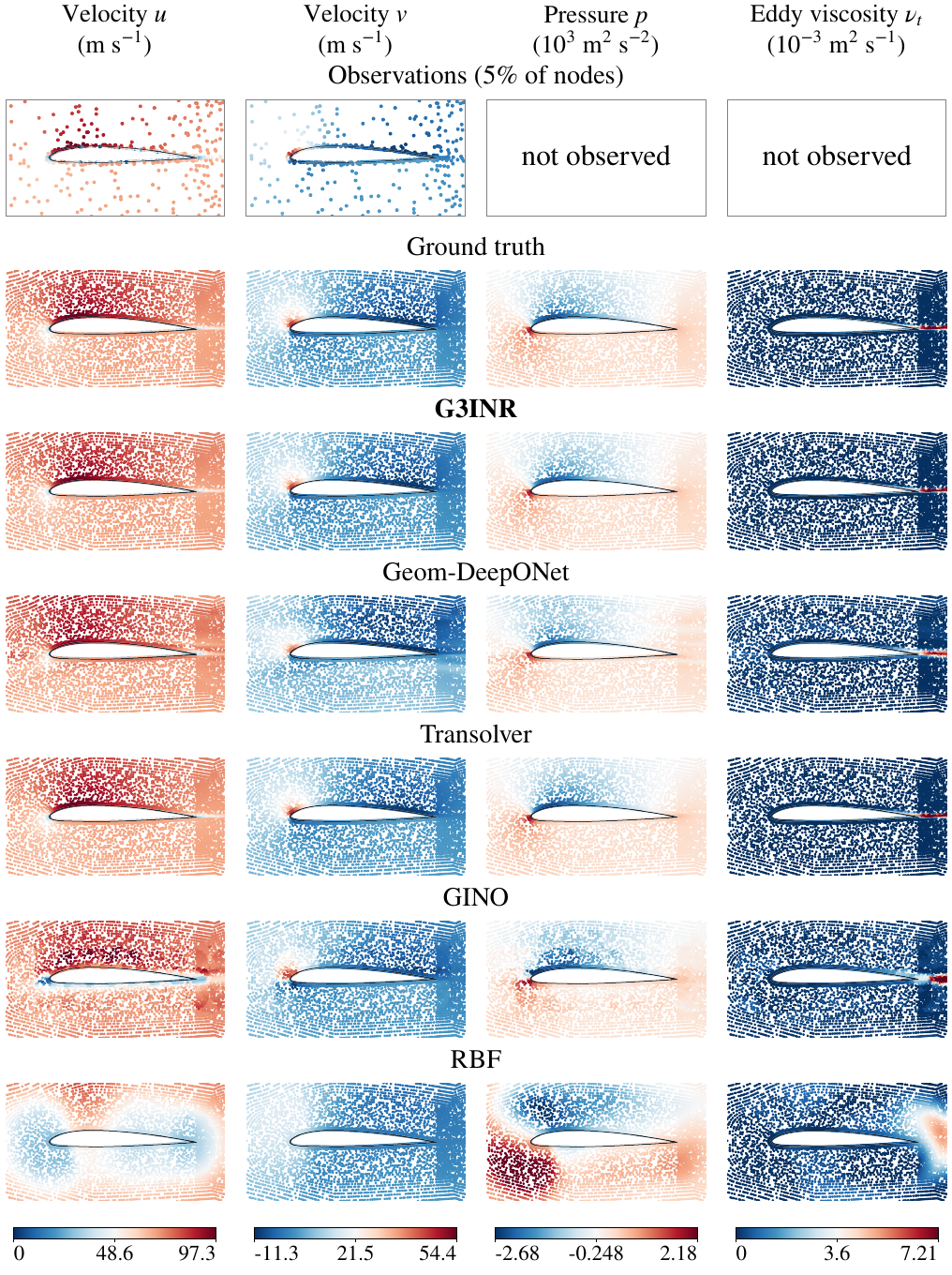}
\caption{\label{fig:wing-b}AirfRANS case 111 at $U_\infty=71.226$ m/s and $\alpha=+3.333^\circ$.}
\end{figure*}
\end{widefloats}

To see why the pressure minimum in Fig.~\ref{fig:cp} lies on opposite sides of the two airfoils, we compare the flow near their leading edges. At positive incidence (Fig.~\ref{fig:wing-b}), the flow accelerates along the upper surface. At negative incidence (Fig.~\ref{fig:wing}), it accelerates along the lower surface. In both cases, G3INR places the pressure minimum on the correct surface near the leading edge.

\begin{widefloats}
\reprintonly{\clearpage}
\begin{figure*}[!htbp]
\centering
\includegraphics[width=0.9\linewidth]{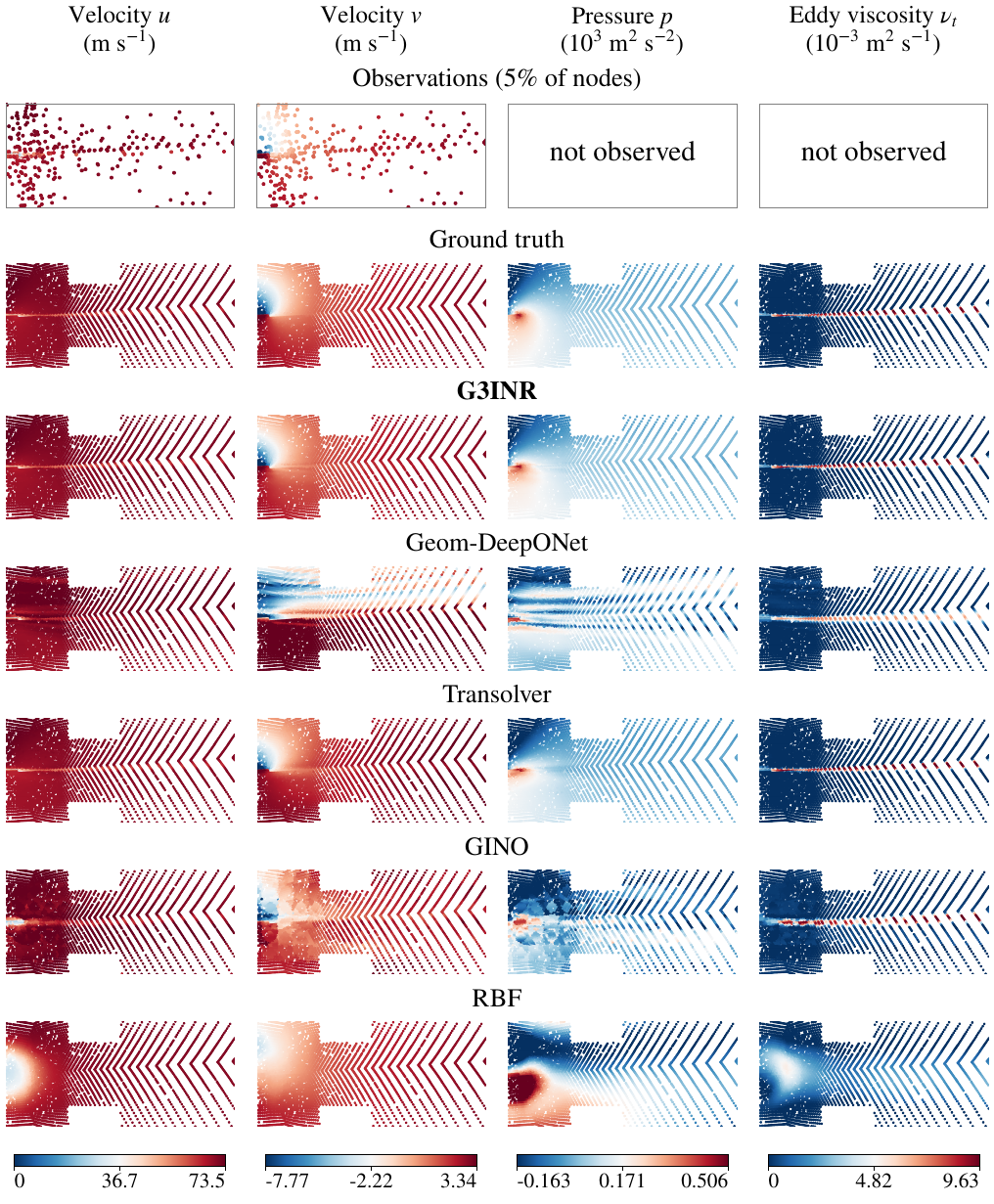}
\caption{\label{fig:wake-b}Near wake of the airfoil in Fig.~\ref{fig:wing-b}.}
\end{figure*}
\end{widefloats}

The changes in velocity and pressure are smaller in the wake than near the airfoil. We therefore use separate color scales in Fig.~\ref{fig:wake-b} to show the flow just downstream of the trailing edge. In the reference solution, the narrow band of high turbulent kinematic viscosity $\nu_t$ follows the region of reduced streamwise velocity. The band curves slightly upwards here and downwards in Fig.~\ref{fig:wake}. G3INR captures the change in direction and keeps the band of high $\nu_t$ aligned with the velocity deficit in both wakes.

\begin{widefloats}
\reprintonly{\clearpage}
\begin{figure*}[!htbp]
\centering
\includegraphics[width=0.865\linewidth]{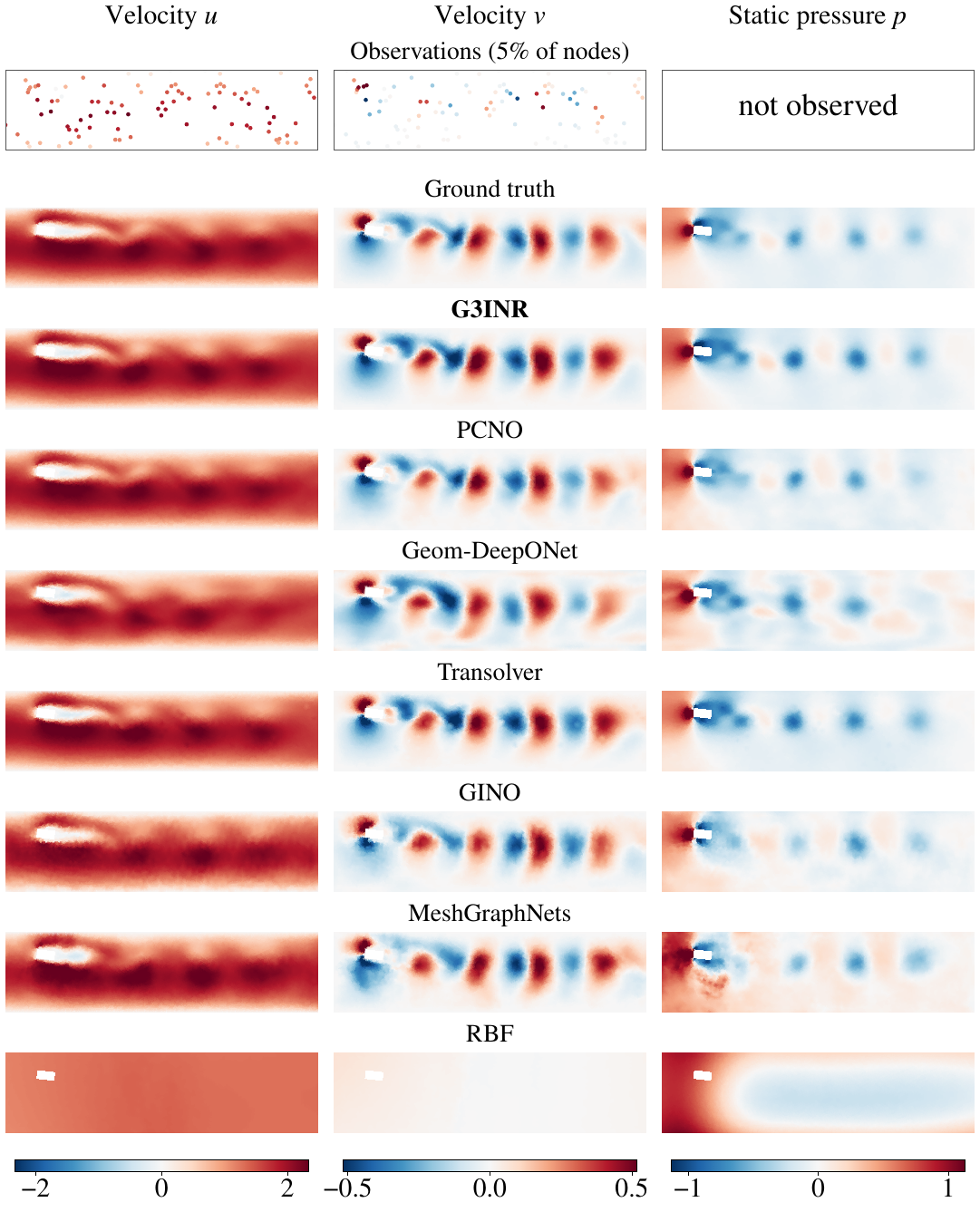}
\caption{\label{fig:single}Single inclined rectangle in ObstacleFlow (geometry 1, time index 97).}
\end{figure*}
\end{widefloats}

In Fig.~\ref{fig:pair}, the ellipse lies in the wake of the triangle. To examine the wake without a second obstacle downstream, we consider the single inclined rectangle in Fig.~\ref{fig:single}. In the reference solution, regions of positive and negative transverse velocity alternate along the wake. G3INR, PCNO and Transolver capture this pattern, while RBF largely misses it. G3INR also captures the spacing of the low-pressure regions in the wake, but some of the predicted pressure minima are too low.

\fullpagebreak
\section{Joint probability densities at unmeasured nodes}\label{app:joint}

To test whether G3INR captures how the fields vary together, we compare joint probability densities. They show, for example, how often high speed and low pressure occur at the same node, regardless of its location. We exclude the 5\% of nodes used as sensors and give equal weight to geometries, cases within each geometry and nodes within each case. We use the same $130\times130$ bins and smoothing for the reference and reconstructed fields.

Figure~\ref{fig:joint-surf} shows the SURF results. In the reference flows, pressures near zero and temperatures near 300 in the dataset units are common over a wide range of speeds. High temperatures occur mainly at low speeds, while low pressures become more frequent at high speeds. G3INR captures both trends but misses some of the lowest pressures in the faster flow.

\begin{widefloats}
\begin{figure*}[!htbp]
\centering
\includegraphics[width=0.822\linewidth,trim=0 17 28 24,clip]{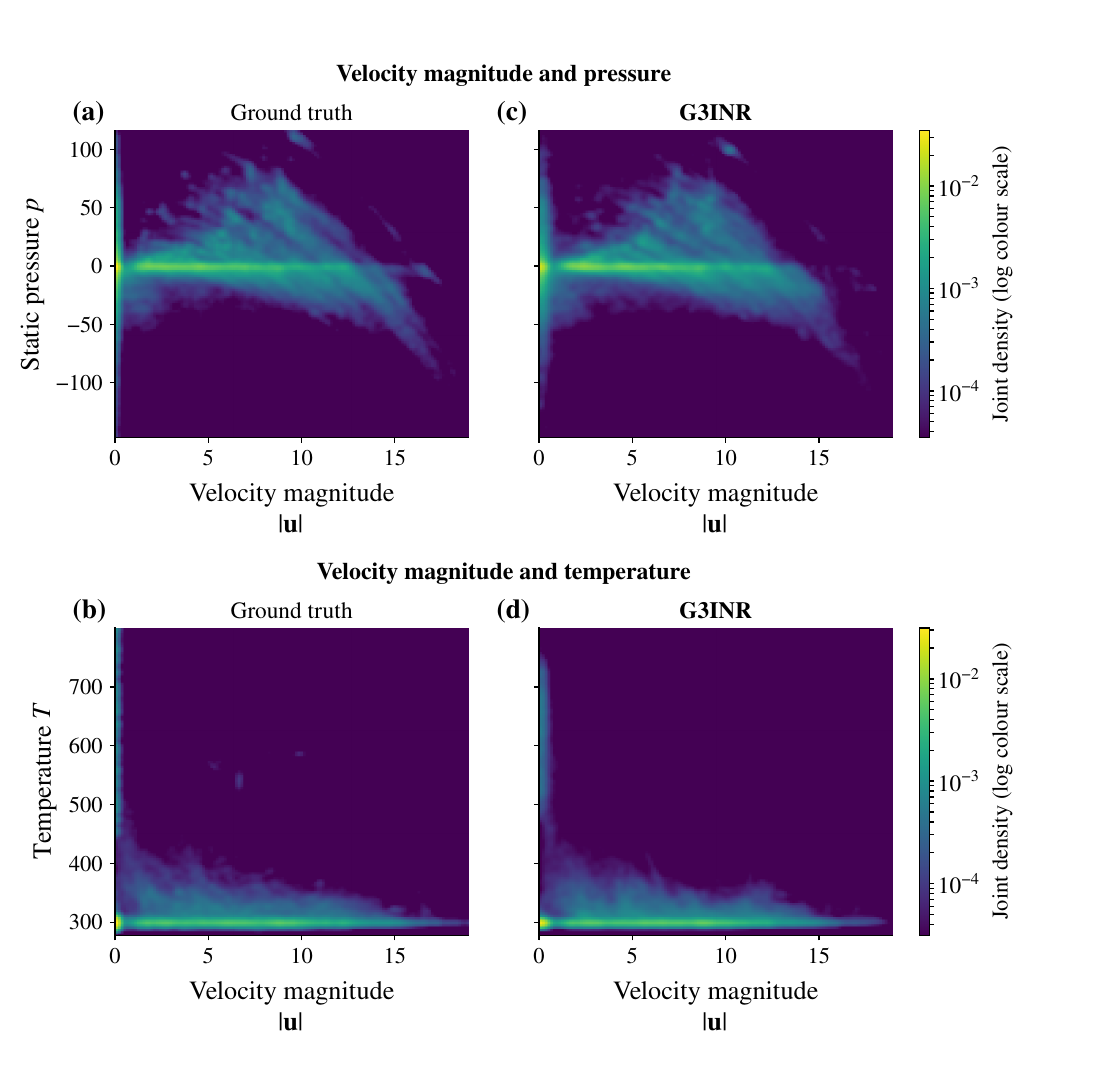}
\caption{\label{fig:joint-surf}Joint probability densities of speed paired with pressure (top) and temperature (bottom) for 512 SURF snapshots from 66 geometries. We average eight RF reconstructions per snapshot.}
\end{figure*}

\reprintonly{\clearpage}
\begin{figure*}[!htbp]
\centering
\includegraphics[width=0.822\linewidth,trim=0 17 28 24,clip]{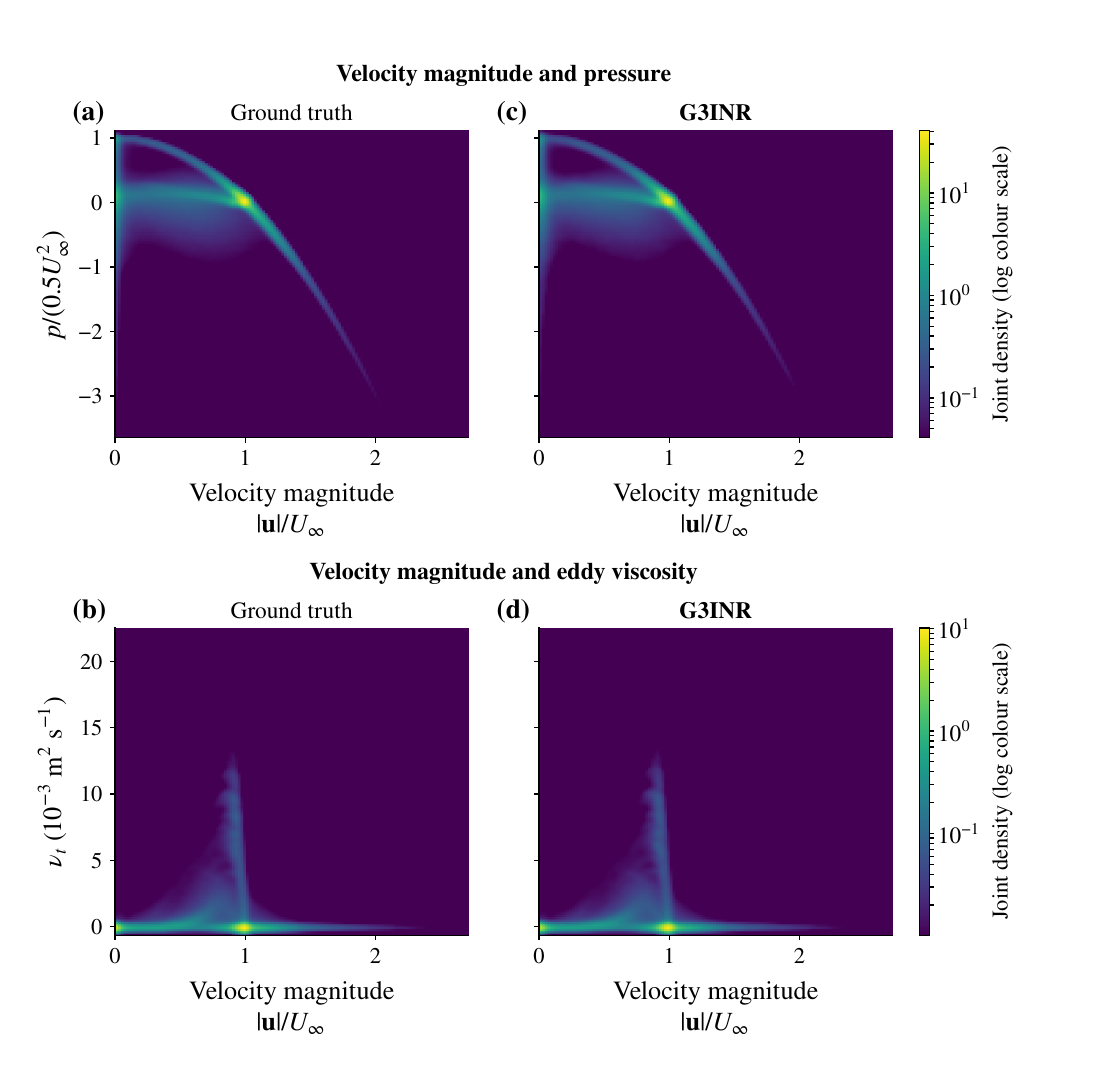}
\caption{\label{fig:joint-air}Joint probability densities of normalized speed paired with dimensionless pressure (top) and eddy viscosity (bottom) for 200 AirfRANS cases. We average 16 RF reconstructions per case.}
\end{figure*}
\end{widefloats}

Figure~\ref{fig:joint-air} shows the corresponding distributions for AirfRANS. In the reference solutions, pressure falls sharply as the local speed increases above the inlet speed $U_\infty$. Over the same range of speeds, the eddy viscosity $\nu_t$ is usually close to zero. High values of $\nu_t$ occur mainly at speeds just below $U_\infty$. G3INR closely follows the reference pressure curve and reproduces the narrow range of speeds at which the eddy viscosity is high.

\section{Reconstruction errors and standard deviations}\label{app:rates}

We test how the number of Euler steps per RF reconstruction affects field errors and node ranking by sample standard deviation. For each dataset in Table~\ref{tab:direct}, we compare eight and 32 steps on two snapshots from each of ten geometries. We keep the measurements, query points, and 32 initial states fixed.

\begin{table*}
\caption{\label{tab:direct}Mean relative $L_2$ errors (\%) over 20 snapshots per dataset at 5\% sampling. RF errors are for the mean of 32 reconstructions. Coverage is for eight Euler steps.}
\begin{ruledtabular}
\begin{tabular}{llrrrr}
 & & \multicolumn{3}{c}{Mean relative $L_2$ error (\%)} & \\
\cline{3-5}
Dataset & Field & Direct & RF (8 steps) & RF (32 steps) & Coverage (\%)\\
\hline
SURF & $u$ & 16.90 & 17.23 & 17.26 & 24.2\\
     & $v$ & 21.05 & 21.21 & 21.24 & 22.7\\
     & $p$ & 41.53 & 41.45 & 41.48 & 21.3\\
     & $T$ & 9.71 & 9.85 & 9.87 & 15.2\\
\hline
ObstacleFlow & $u$ & 9.54 & 9.54 & 9.56 & 10.7\\
     & $v$ & 23.10 & 23.15 & 23.19 & 8.0\\
     & $p$ & 19.62 & 19.40 & 19.45 & 11.3\\
\end{tabular}
\end{ruledtabular}
\end{table*}
\begin{table*}
\caption{\label{tab:rf-draw-errors}Mean relative $L_2$ errors (\%) for the 264 SURF and 86 ObstacleFlow snapshots in Fig.~\ref{fig:rf-draws}. Each field has equal weight in the average.}
\begin{ruledtabular}
\begin{tabular}{lrrrrrrrrr}
 & \multicolumn{5}{c}{Mean relative $L_2$ error for SURF (\%)} & \multicolumn{4}{c}{Mean relative $L_2$ error for ObstacleFlow (\%)}\\
\cline{2-6}\cline{7-10}
$K$ & $u$ & $v$ & $p$ & $T$ & Mean & $u$ & $v$ & $p$ & Mean\\
\hline
Direct & 16.66 & 19.52 & 48.67 & 10.18 & 23.75 & 8.80 & 26.18 & 20.71 & 18.56\\
1 & 16.71 & 19.54 & 45.67 & 10.23 & 23.04 & 8.63 & 25.97 & 20.32 & 18.31\\
4 & 16.54 & 19.38 & 45.42 & 10.15 & 22.87 & 8.62 & 25.94 & 20.28 & 18.28\\
8 & 16.51 & 19.35 & 45.37 & 10.13 & 22.84 & 8.62 & 25.94 & 20.28 & 18.28\\
16 & 16.50 & 19.34 & 45.35 & 10.13 & 22.83 & 8.62 & 25.94 & 20.28 & 18.28\\
32 & 16.49 & 19.33 & 45.34 & 10.12 & 22.82 & 8.62 & 25.94 & 20.27 & 18.28\\
\end{tabular}
\end{ruledtabular}
\end{table*}

The RF mean gives slightly smaller pressure errors than the direct prediction on these snapshots. Increasing the number of steps changes each mean error by at most 0.05 percentage points. Averaged over snapshots and fields, the Spearman correlation between the two node rankings is 0.9997 for SURF and 0.9998 for ObstacleFlow. Eight steps thus give nearly the same errors and rankings as 32.

FlowReconBench~\cite{recon} estimates intervals from the distribution of predictions. Here we check how often $\bar y_{if}\pm1.96s_{f,i}$ contains the reference value. With eight steps, this interval covers only 20.9\% of values in SURF and 10.0\% in ObstacleFlow, weighting fields equally. The intervals are too narrow for the intended 95\% coverage.

Widening all intervals by the same factor leaves the node rankings unchanged. To see whether these rankings help locate large errors in the direct prediction [Eq.~(\ref{eq:direct})], we keep the 20\% of unmeasured nodes selected by $s$ in Fig.~\ref{fig:surf-risk} and by $s_p$ in Fig.~\ref{fig:obs-risk}. On average, these nodes capture 64.0\% of the squared velocity error in SURF (264 snapshots) and 57.7\% of the squared pressure error in ObstacleFlow (86 snapshots). The same nodes thus reveal large errors even in predictions made without RF.

How consistently do repeated RF reconstructions identify the same nodes? We divide the 32 reconstructions of each snapshot into groups of $K=4,8,16$ or 32. For each group, we select the 20\% of unmeasured nodes with the largest $s$ or $s_p$. The direct prediction stays fixed.

\begin{figure}
\centering
\includegraphics[width=\linewidth]{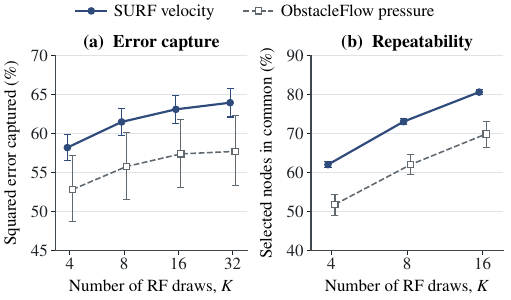}
\caption{\label{fig:rf-draws}Effect of the number of RF reconstructions $K$ at 5\% sampling. (a) Squared error captured in the direct prediction. (b) Percentage of selected nodes common to two successive groups. Bars show 95\% confidence intervals from resampling geometries.}
\end{figure}

Figure~\ref{fig:rf-draws}(a) shows the fraction of squared error captured [Eq.~(\ref{eq:capture})], averaged over groups and then snapshots. From $K=16$ to 32 it rises by 0.85 percentage points in SURF and 0.32 in ObstacleFlow. Figure~\ref{fig:rf-draws}(b) compares pairs of successive groups, using each group once. At $K=16$, the selections overlap by 80.7\% and 69.9\%, respectively. Panel (b) ends at $K=16$ because only one group remains at $K=32$. As $K$ increases, the selections become more consistent, with little further gain in error captured beyond $K=16$.

Does averaging more RF reconstructions improve the predicted fields? For Table~\ref{tab:rf-draw-errors}, we average each group of $K$ reconstructions before computing errors over all nodes, including sensors. We then average the errors over groups and snapshots. Two SURF snapshots with large pressure errors account for 79\% of the decrease in the four-field mean error from the direct prediction to $K=32$. On both datasets, increasing $K$ from four to 32 has little effect on the mean error in any field.

Tables~\ref{tab:surf-rates} and~\ref{tab:obs-rates} give the errors at each sampling rate for all seven methods.

Alongside the means in Figs.~\ref{fig:surf-rate} and~\ref{fig:obs-rate}, each table gives the standard deviation of the errors across snapshots, including snapshots of the same geometry. In Eq.~(\ref{eq:sample-std}), the sample standard deviation instead measures how much the prediction at one node varies across reconstructions of a single snapshot.

In SURF (Table~\ref{tab:surf-rates}), the pressure error for MeshGraphNets has a standard deviation larger than its mean at every sampling rate. In ObstacleFlow (Table~\ref{tab:obs-rates}), the mean errors in $u$ for G3INR and MeshGraphNets differ by less than one percentage point at 5\% sampling. The standard deviations, however, are 6.74 and 2.80 percentage points, respectively. The methods give similar accuracy in $u$ on average, but the error varies more across snapshots for G3INR.

\begin{table*}
\caption{\label{tab:surf-rates}SURF relative $L_2$ errors (\%) by sampling rate. Entries give the mean $\pm$ population standard deviation across 512 snapshots.}
\ratetablesetup
\settowidth{\ratewidth}{$000.00$}
\begin{ruledtabular}
\begin{tabular}{llccccc}
 & & \multicolumn{5}{c}{Relative $L_2$ error (\%) at each sampling rate} \\
\cline{3-7}
Field & Method & 1\% & 2\% & 5\% & 7\% & 10\% \\\hline
\ratefield{u} & G3INR & \ratepair{24.62}{8.60} & \ratepair{19.84}{7.23} & \ratepair{16.20}{5.83} & \ratepair{15.77}{5.65} & \ratepair{14.91}{5.55} \\
 & MeshGraphNets & \ratepair{33.00}{19.79} & \ratepair{23.29}{12.42} & \ratepair{13.25}{6.12} & \ratepair{10.68}{4.92} & \ratepair{8.82}{4.47} \\
 & Transolver & \ratepair{30.05}{11.62} & \ratepair{27.25}{10.02} & \ratepair{24.87}{8.77} & \ratepair{24.03}{8.35} & \ratepair{23.46}{8.01} \\
 & PCNO & \ratepair{43.95}{24.83} & \ratepair{38.83}{20.07} & \ratepair{33.90}{15.07} & \ratepair{32.58}{13.93} & \ratepair{31.28}{12.88} \\
 & Geom-DeepONet & \ratepair{34.08}{9.71} & \ratepair{31.94}{8.78} & \ratepair{29.93}{8.29} & \ratepair{29.46}{8.13} & \ratepair{29.14}{8.23} \\
 & GINO & \ratepair{44.20}{13.78} & \ratepair{37.69}{10.68} & \ratepair{31.12}{7.90} & \ratepair{29.93}{7.69} & \ratepair{28.51}{7.40} \\
 & RBF & \ratepair{58.09}{6.84} & \ratepair{57.51}{7.36} & \ratepair{55.20}{6.73} & \ratepair{54.51}{6.46} & \ratepair{53.78}{6.30} \\
\hline
\ratefield{v} & G3INR & \ratepair{28.00}{13.20} & \ratepair{22.54}{12.14} & \ratepair{18.37}{9.29} & \ratepair{18.12}{9.55} & \ratepair{17.32}{9.09} \\
 & MeshGraphNets & \ratepair{34.67}{18.03} & \ratepair{26.13}{15.01} & \ratepair{16.20}{11.09} & \ratepair{13.89}{10.69} & \ratepair{11.22}{7.78} \\
 & Transolver & \ratepair{33.54}{17.66} & \ratepair{30.34}{16.24} & \ratepair{26.97}{13.96} & \ratepair{26.09}{13.59} & \ratepair{25.34}{13.19} \\
 & PCNO & \ratepair{47.30}{23.91} & \ratepair{42.64}{21.59} & \ratepair{38.04}{19.60} & \ratepair{36.61}{18.99} & \ratepair{35.24}{18.44} \\
 & Geom-DeepONet & \ratepair{43.96}{20.12} & \ratepair{40.84}{19.06} & \ratepair{38.79}{18.68} & \ratepair{38.06}{18.42} & \ratepair{37.81}{18.75} \\
 & GINO & \ratepair{46.89}{18.42} & \ratepair{40.69}{17.57} & \ratepair{33.70}{15.28} & \ratepair{32.00}{15.14} & \ratepair{30.02}{14.43} \\
 & RBF & \ratepair{71.23}{13.27} & \ratepair{70.20}{12.89} & \ratepair{64.33}{14.15} & \ratepair{61.99}{14.34} & \ratepair{60.00}{13.74} \\
\hline
\ratefield{p} & G3INR & \ratepair{49.27}{17.94} & \ratepair{41.41}{19.93} & \ratepair{35.72}{14.69} & \ratepair{35.01}{14.93} & \ratepair{33.97}{15.06} \\
 & MeshGraphNets & \ratepair{117.05}{248.01} & \ratepair{92.63}{238.50} & \ratepair{76.29}{239.28} & \ratepair{72.79}{236.72} & \ratepair{70.23}{233.83} \\
 & Transolver & \ratepair{63.06}{39.69} & \ratepair{60.09}{37.38} & \ratepair{57.04}{34.10} & \ratepair{56.22}{34.01} & \ratepair{55.39}{33.66} \\
 & PCNO & \ratepair{116.74}{137.48} & \ratepair{101.49}{113.36} & \ratepair{86.87}{84.50} & \ratepair{83.09}{77.70} & \ratepair{79.47}{71.70} \\
 & Geom-DeepONet & \ratepair{93.99}{57.14} & \ratepair{89.15}{55.56} & \ratepair{83.87}{47.84} & \ratepair{81.98}{46.97} & \ratepair{81.13}{47.86} \\
 & GINO & \ratepair{81.03}{40.95} & \ratepair{68.59}{31.90} & \ratepair{59.52}{24.43} & \ratepair{57.47}{25.47} & \ratepair{56.90}{27.14} \\
 & RBF & \ratepair{112.76}{68.33} & \ratepair{108.22}{62.55} & \ratepair{98.52}{52.34} & \ratepair{98.92}{55.23} & \ratepair{100.18}{57.80} \\
\hline
\ratefield{T} & G3INR & \ratepair{11.52}{5.43} & \ratepair{11.30}{5.22} & \ratepair{10.77}{5.38} & \ratepair{10.69}{5.30} & \ratepair{10.49}{5.21} \\
 & MeshGraphNets & \ratepair{9.45}{4.11} & \ratepair{9.35}{4.17} & \ratepair{9.14}{4.19} & \ratepair{9.11}{4.22} & \ratepair{9.02}{4.20} \\
 & Transolver & \ratepair{13.82}{4.60} & \ratepair{13.71}{4.68} & \ratepair{13.38}{4.71} & \ratepair{13.31}{4.72} & \ratepair{13.27}{4.72} \\
 & PCNO & \ratepair{12.43}{4.49} & \ratepair{12.41}{4.49} & \ratepair{12.36}{4.48} & \ratepair{12.33}{4.49} & \ratepair{12.30}{4.48} \\
 & Geom-DeepONet & \ratepair{10.85}{4.53} & \ratepair{10.80}{4.38} & \ratepair{10.78}{4.20} & \ratepair{10.91}{4.20} & \ratepair{10.85}{4.21} \\
 & GINO & \ratepair{18.60}{4.89} & \ratepair{17.45}{4.83} & \ratepair{16.76}{4.48} & \ratepair{16.78}{4.46} & \ratepair{16.58}{4.52} \\
 & RBF & \ratepair{20.63}{3.91} & \ratepair{20.62}{3.89} & \ratepair{20.50}{3.95} & \ratepair{20.47}{3.97} & \ratepair{20.45}{3.96} \\
\end{tabular}
\end{ruledtabular}
\end{table*}
\begin{table*}
\caption{\label{tab:obs-rates}ObstacleFlow relative $L_2$ errors (\%) by sampling rate. Entries give the mean $\pm$ population standard deviation across 516 snapshots.}
\ratetablesetup
\settowidth{\ratewidth}{$000.00$}
\begin{ruledtabular}
\begin{tabular}{llccccc}
 & & \multicolumn{5}{c}{Relative $L_2$ error (\%) at each sampling rate} \\
\cline{3-7}
Field & Method & 1\% & 2\% & 5\% & 7\% & 10\% \\\hline
\ratefield{u} & G3INR & \ratepair{13.33}{8.10} & \ratepair{10.27}{7.41} & \ratepair{8.77}{6.74} & \ratepair{8.60}{6.81} & \ratepair{8.47}{6.80} \\
 & MeshGraphNets & \ratepair{23.89}{9.88} & \ratepair{15.89}{5.40} & \ratepair{9.54}{2.80} & \ratepair{8.03}{2.55} & \ratepair{6.70}{1.94} \\
 & Transolver & \ratepair{11.20}{7.11} & \ratepair{9.64}{7.06} & \ratepair{8.53}{6.48} & \ratepair{8.27}{6.39} & \ratepair{8.01}{6.23} \\
 & PCNO & \ratepair{11.58}{6.27} & \ratepair{9.10}{5.24} & \ratepair{7.18}{3.90} & \ratepair{6.73}{3.73} & \ratepair{6.36}{3.51} \\
 & Geom-DeepONet & \ratepair{25.15}{8.73} & \ratepair{18.81}{6.41} & \ratepair{16.04}{6.08} & \ratepair{15.61}{6.18} & \ratepair{15.38}{6.26} \\
 & GINO & \ratepair{22.01}{7.22} & \ratepair{15.63}{4.36} & \ratepair{11.85}{3.30} & \ratepair{11.19}{3.10} & \ratepair{10.59}{2.96} \\
 & RBF & \ratepair{53.25}{7.77} & \ratepair{52.08}{7.33} & \ratepair{51.39}{7.21} & \ratepair{50.72}{6.96} & \ratepair{49.88}{6.76} \\
\hline
\ratefield{v} & G3INR & \ratepair{40.26}{17.12} & \ratepair{30.75}{15.06} & \ratepair{25.86}{14.37} & \ratepair{25.33}{14.02} & \ratepair{24.90}{13.93} \\
 & MeshGraphNets & \ratepair{53.91}{13.71} & \ratepair{38.80}{9.49} & \ratepair{23.72}{5.78} & \ratepair{19.53}{4.24} & \ratepair{16.37}{3.68} \\
 & Transolver & \ratepair{34.38}{16.07} & \ratepair{28.24}{13.03} & \ratepair{23.83}{11.78} & \ratepair{22.91}{11.59} & \ratepair{22.31}{11.42} \\
 & PCNO & \ratepair{34.50}{12.12} & \ratepair{26.13}{9.14} & \ratepair{20.31}{7.50} & \ratepair{18.94}{7.09} & \ratepair{17.87}{6.88} \\
 & Geom-DeepONet & \ratepair{68.81}{17.44} & \ratepair{57.50}{15.16} & \ratepair{50.47}{13.77} & \ratepair{49.27}{14.09} & \ratepair{48.52}{14.12} \\
 & GINO & \ratepair{52.45}{11.25} & \ratepair{41.38}{9.89} & \ratepair{32.75}{8.59} & \ratepair{31.07}{8.24} & \ratepair{29.49}{7.80} \\
 & RBF & \ratepair{101.77}{3.50} & \ratepair{100.24}{2.17} & \ratepair{98.46}{2.84} & \ratepair{97.97}{3.56} & \ratepair{95.91}{4.70} \\
\hline
\ratefield{p} & G3INR & \ratepair{29.32}{14.01} & \ratepair{23.33}{11.79} & \ratepair{20.03}{11.28} & \ratepair{19.48}{10.78} & \ratepair{19.20}{10.61} \\
 & MeshGraphNets & \ratepair{65.75}{33.33} & \ratepair{52.79}{18.14} & \ratepair{47.47}{19.10} & \ratepair{46.44}{18.86} & \ratepair{45.83}{18.80} \\
 & Transolver & \ratepair{24.82}{11.54} & \ratepair{21.57}{10.68} & \ratepair{18.80}{9.56} & \ratepair{18.34}{9.34} & \ratepair{18.28}{9.43} \\
 & PCNO & \ratepair{33.21}{17.61} & \ratepair{26.60}{13.50} & \ratepair{21.65}{10.50} & \ratepair{20.33}{9.87} & \ratepair{19.37}{9.46} \\
 & Geom-DeepONet & \ratepair{55.21}{17.56} & \ratepair{44.67}{12.29} & \ratepair{39.06}{10.03} & \ratepair{37.96}{9.73} & \ratepair{37.17}{9.46} \\
 & GINO & \ratepair{44.84}{13.63} & \ratepair{33.88}{8.31} & \ratepair{26.93}{5.87} & \ratepair{25.35}{5.67} & \ratepair{24.21}{5.70} \\
 & RBF & \ratepair{93.66}{29.05} & \ratepair{91.90}{27.95} & \ratepair{91.71}{27.74} & \ratepair{92.36}{28.22} & \ratepair{92.86}{28.50} \\
\end{tabular}
\end{ruledtabular}
\end{table*}

\fullpagebreak
\section{Grid implementation for FlowBench}\label{app:flowbench}

In FlowBench, the obstacle boundary may pass through regions with no velocity sensors. To retain its shape, we encode the entire $128\times128$ grid, including the solid cells. We restrict velocity measurements, training targets and error evaluation to fluid cells.

Three convolutional networks process the normalized Grashof number $\Gr$ (the same at every grid point), the fluid mask and the signed distance to the boundary. Each network uses three $3\times3$ convolutions with 32, 64 and 128 output channels, respectively. Batch normalization and a rectified linear activation follow each convolution. After the second and third convolutions, $2\times2$ max pooling reduces the grid first to $64\times64$ and then to $32\times32$. At each of the 1024 remaining locations, the three networks produce vectors of lengths 64, 64 and 128. We concatenate them to form one grid token of length 256.

At each sensor, two multilayer perceptrons map the grid indices and the two standardized velocities to separate 128-dimensional vectors. We concatenate these vectors to form a sensor token. The Grashof number sets the scale and shift of both the grid tokens $B$ and the sensor tokens $O$ through Eq.~(\ref{eq:modulation}). In the point-cloud encoder [Eq.~(\ref{eq:pooling})], each sensor token combines features from the geometry points. Here we reverse the direction of cross-attention so that each grid location combines information from all $N_i$ sensors. With $M=d=256$, the encoder computes
\begin{equation}
 \begin{gathered}
  H=\mathrm{CA}(B,O)\in\R^{1024\times256}, \\
  C=\mathrm{CA}\bigl(L,\mathrm{SA}^{2}(H)\bigr)\in\R^{256\times256}.
 \end{gathered}
 \label{eq:flowbench-pool}
\end{equation}
Each row of $H$ now corresponds to a location on the $32\times32$ grid. Two self-attention blocks exchange information across these locations. The 256 learned queries $L$ then combine the 1024 grid tokens to form $C$. Both the processor and RF use $C$.

To reconstruct the flow on the original grid, the decoder maps the row and column indices of each requested fluid cell to a query vector. Cross-attention combines each query with the latent vectors from the processor or RF. This is how $\Gr$ enters the decoder. Two self-attention blocks then relate the query points to one another. The decoder jointly predicts $u$, $v$, pressure and temperature at each cell. Pressure is relative to its mean over the fluid cells.
\section{Datasets, training, evaluation and inference cost}
\label{app:protocols}

\subsection{Training and test geometries}
\label{sec:data}

We train G3INR separately on each dataset. To test reconstruction on unseen geometries, we keep all cases with the same geometry in one set. Each case in Table~\ref{tab:sets} is a steady solution or a snapshot of an unsteady flow. The only measurements are the two velocity components $u$ and $v$.

For Figs.~\ref{fig:surf-risk} and~\ref{fig:obs-risk}, we use two snapshots per test geometry so that each geometry contributes equally when we assess how well RF locates large errors. We retain the two snapshots per geometry used in Table~\ref{tab:direct}. For each remaining geometry, we draw one snapshot from each half of the trajectory.

\begin{table*}
\caption{\label{tab:sets}Inputs and unmeasured fields for each dataset. The last column gives the numbers of test geometries and cases, respectively, in the main comparisons.}
\begin{ruledtabular}
\begin{tabular}{llllr}
Dataset & Geometry data & Conditions & Unmeasured fields & Counts\\
\hline
SURF & Node labels & Time, $k$, $c_p$ & $p,T$ & 66 / 512\\
AirfRANS & Wall distance & $U_\infty,\alpha$ & $p,\nu_t$ & 200 / 200\\
ObstacleFlow & Node labels & Time & $p$ & 43 / 516\\
FlowBench & Distance, mask & $\Gr$ & $p,T$ & 27 / 224\\
\end{tabular}
\end{ruledtabular}
\end{table*}

In the Topo subset of SURF~\cite{surf}, we use 1051 pipe flow trajectories for training, 132 for validation and 132 for testing. Inputs include node types from the pipe mask, normalized time, thermal conductivity $k$ and heat capacity $c_p$. For the main comparison, we sample 60 of the 300 time steps in each of 66 test pipes. We take one snapshot per pipe, then draw 446 more without replacement (seed 20261025). We use these 512 snapshots in Figs.~\ref{fig:surf-rate} and~\ref{fig:ablation}. Figure~\ref{fig:surf-risk} uses 264 snapshots from all 132 test pipes.

AirfRANS~\cite{airfrans} provides steady Reynolds-averaged flows around airfoils from the four- and five-digit NACA series. We keep the 200 test airfoils and split the remaining airfoils within each series to obtain 720 training and 80 validation cases (seed 2026). The inputs include wall distance, inlet speed $U_\infty$ and angle of attack $\alpha$. We sample 20\,000 nodes per airfoil by region (Fig.~\ref{fig:regions}). We keep all surface nodes, 8000 fluid nodes within 0.02 chord lengths of the wall, 3500 in the transition region and up to 1000, 1500 and 1500 in successive wake regions. The remaining nodes come from the airfoil region. We use the surface line elements only to integrate pressure.

We computed 429 ObstacleFlow trajectories on the meshes of Schm\"ocker et~al.~\cite{obstacle} After shuffling them (seed 42), we train on the first 386. The 43 test geometries (30 single obstacles and 13 pairs) also serve to monitor training. Inlet velocity varies between trajectories in the $[0,1.6]\times[0,0.41]$ channel. The model also receives coordinates, node types and normalized time. We use 12 snapshots per geometry in Fig.~\ref{fig:obs-rate} and two in Fig.~\ref{fig:obs-risk}.

In FlowBench~\cite{flowbench}, $\Gr$ varies at fixed Reynolds number. After screening for extreme pressures and high mean absolute pressure over the fluid cells, we retain 2092 of 2990 cases. We group cases by their $128\times128$ obstacle masks. Splitting geometries within the Harmonics, NURBS and SkelNetOn families (seed 2026) gives 209 training, 26 validation and 27 test geometries (1649, 219 and 224 cases). We measure velocities and evaluate errors only in fluid cells. We subtract the mean pressure over these cells in each case, so only pressure differences can be recovered.

\begin{table*}
\caption{\label{tab:training}Training steps and number of RF reconstructions $K$ per case in the main comparisons. The last column covers PCNO where applicable, Transolver, Geom-DeepONet and the network used with RBF. Dashes indicate omitted comparisons.}
\begin{ruledtabular}
\begin{tabular}{lrrrrrr}
 & \multicolumn{2}{c}{G3INR training steps ($10^3$)} & & \multicolumn{3}{c}{Baseline training steps ($10^3$)}\\
\cline{2-3}\cline{5-7}
Dataset & Stage 1 & RF & $K$ & MeshGraphNets & GINO & Others\\
\hline
SURF &100&100&8&100&50&100\\
AirfRANS &50&50&16&---&50&50\\
ObstacleFlow &500&100&8&50&50&500\\
FlowBench &100&100&8&---&---&---\\
\end{tabular}
\end{ruledtabular}
\end{table*}

\subsection{Training settings and model comparisons}
\label{sec:training}

For each training case we draw $r$ uniformly from $[0.01,0.20]$ and select distinct sensors. We give nodes or fluid cells equal weight in the training means and standard deviations, except in ObstacleFlow, where G3INR weights nodes by their control areas.

In the first stage we sample queries separately from sensors. For SURF and ObstacleFlow we choose either 50\% of the nodes at random or the 10\% nearest a random point, with equal probability. Each case has equal weight in the loss. For AirfRANS and FlowBench we sample 80\% of the nodes and 20\% of the fluid cells, respectively, and average over valid queries in the batch. We evaluate all retained nodes or fluid cells at test time.

We use $(M,d,n_p)=(512,512,4)$ for AirfRANS and $(256,256,2)$ otherwise. The input, query and output networks each have three linear layers with GELU activations between them. Each block uses eight attention heads, a feed-forward network of width $2d$ and no dropout. In $E_\theta$, $P_\theta$ and $D_\theta$, we normalize inputs before each sublayer, use residual connections and mask padding. RF adds a learned position vector and a linear projection of the corresponding row of $C$ to each latent vector. We separately project the mean of the rows of $C$ and a 256-dimensional sinusoidal encoding of $t$. Their sum controls normalization in all four RF blocks and the output layer. Both stages use AdamW with a learning rate of $10^{-4}$. Weight decay is $10^{-2}$ in stage one and $10^{-5}$ in RF training. Table~\ref{tab:training} lists the training steps.

We adapt the authors' code for GINO~\cite{gino} (four Fourier layers, 16 modes per axis), Transolver~\cite{transolver} (five layers, 32 slices) and PCNO~\cite{pcno} (width 128, 16 modes per axis) to use sparse measurements. We implement MeshGraphNets~\cite{mgn} (15 message-passing steps, width 128) and Geom-DeepONet~\cite{geom} (hidden width 64, sine frequency $\omega_0=10$) in PyTorch. RBF uses Gaussian interpolation with up to 64 nearby sensors (128 for AirfRANS) and a network to infer the other fields. We train all baselines on full reference fields.

We provide all methods with measurements from the same sensors. As we increase the sampling rate, we retain the existing sensors. For SURF and ObstacleFlow we use 1\%, 2\%, 5\%, 7\% and 10\% sampling, with sensors fixed across snapshots of each geometry. For AirfRANS we use 1\% and 5\% sampling. At 5\% sampling, Geom-DeepONet retains 512 of the 1000 measured velocity pairs for its observation encoder. We omit MeshGraphNets and PCNO because the point clouds lack mesh connectivity. For FlowBench we compare G3INR with the reference fields at 5\% sampling.

To test the role of the measured velocities in SURF, we set both standardized components to zero throughout training and inference. In AirfRANS we set them to zero or shuffle the pairs among sensors only at inference. We keep the geometry, conditions, sensors and initial RF states fixed (one for SURF and 16 for AirfRANS).

\subsection{Field errors, forces and heat transfer}
\label{sec:metrics}

For each case, we compute the relative $L_2$ error of each field in physical units and average these errors with equal weights,
\begin{equation}
 \begin{gathered}
  e_f=\frac{\left[\sum_{i\in\mathcal V}(\bar y_{if}-y_{if})^2\right]^{1/2}}
 {\left[\sum_{i\in\mathcal V}y_{if}^2\right]^{1/2}}, \\
  e_{\mathrm{avg}}=\frac1F\sum_{f=1}^F e_f .
 \end{gathered}
 \label{eq:error}
\end{equation}
The sums include sensors. In FlowBench we subtract the mean over fluid cells from each pressure field separately.

We average errors over cases except in Fig.~\ref{fig:gr}, which shows medians for each $\Gr$ range. In Fig.~\ref{fig:regions} the reference pressure can be small far downstream. To compare regions on the same scale, we divide each regional root-mean-square (rms) error by the rms of the reference field over all 20\,000 nodes.

For Fig.~\ref{fig:air-distance}, we linearly interpolate each airfoil surface at 200 equally spaced positions from $x/c=0.005$ to $0.995$, where $c$ is the chord length. We measure the distance between two shapes by the rms of the 400 differences in $y/c$.

In Figs.~\ref{fig:surf-risk} and~\ref{fig:obs-risk} we exclude the 5\% of nodes used as sensors, even for pressure. At each node $i\in U=\mathcal V\setminus S$, we compute $s_i=(s_{u,i}^2+s_{v,i}^2)^{1/2}$ for SURF or $s_i=s_{p,i}$ for ObstacleFlow [Eq.~(\ref{eq:sample-std})] using 32 RF reconstructions unless stated otherwise. For comparison we use the distance to the nearest sensor, $d_i=\min_{j\in S}\|\bm x_i-\bm x_j\|_2$. We select the $\lceil q|U|\rceil$ nodes with the largest $s_i$ or $d_i$. For either set $A_q$, we evaluate the RF mean or, where indicated, the direct prediction. Let $b_i$ be the sum of the squared errors in $u$ and $v$ for SURF or the squared pressure error for ObstacleFlow. The fraction of squared error at the selected nodes is
\begin{equation}
 C(q)=\frac{\sum_{i\in A_q}b_i}{\sum_{i\in U}b_i}.
 \label{eq:capture}
\end{equation}
\begin{table*}
\caption{\label{tab:inference-cost}Cost per case at 5\% sampling. Columns give mean operation counts (billions of multiply--accumulates, GMAC), median time and peak GPU memory (MiB).}
\begin{ruledtabular}
\begin{tabular}{lrrrrrr}
 & \multicolumn{3}{c}{SURF} & \multicolumn{3}{c}{AirfRANS}\\
\cline{2-4}\cline{5-7}
$K$ & GMAC & Time (ms) & MiB & GMAC & Time (ms) & MiB\\
\hline
Direct & 10.1 & 10.98 & 53.4 & 1\,479.3 & 174.40 & 515.6\\
1 & 15.4 & 31.66 & 70.0 & 1\,519.1 & 194.61 & 583.7\\
4 & 57.4 & 113.62 & 70.0 & 5\,839.3 & 727.24 & 583.7\\
8 & 113.3 & 220.48 & 70.0 & 11\,599.7 & 1\,436.50 & 583.7\\
16 & 225.2 & 441.77 & 70.0 & 23\,120.4 & 2\,855.03 & 583.7\\
32 & 449.0 & 874.69 & 70.0 & 46\,161.8 & 5\,692.32 & 583.7\\
\end{tabular}
\end{ruledtabular}
\end{table*}

We average $C(q)$ over snapshots. Random selection gives $|A_q|/|U|\simeq q$ on average. For 95\% confidence intervals on $C(q)$ and paired differences, we resample entire geometries 4000 times.

For the 13 obstacle pairs in Fig.~\ref{fig:interaction}(b), we select $A_{0.2}$ across the channel and evaluate both sums in Eq.~(\ref{eq:capture}) within each region. We first mark the obstacle surfaces and enclose each obstacle in a rectangle aligned with the axes. The gap between the facing edges spans the full vertical extent of both rectangles. The wake includes the remaining nodes up to $5H$ downstream of either rectangle and within $2H$ of its horizontal centerline, where $H$ is its height. All other nodes form the far field.

In Fig.~\ref{fig:cp}, $C_p=2p/U_\infty^2$ with kinematic pressure $p$. For each surface segment $e$, let $p_e$ be the mean pressure at its endpoints, $\ell_e$ its length and $\bm n_e$ its normal in the AirfRANS convention. For unit chord, rotating the pressure force into the wind axes gives
\begin{equation}
 \begin{pmatrix} C_{D,p}\\ C_{L,p} \end{pmatrix} =
 \frac{2}{U_\infty^2}
 \begin{pmatrix}\cos\alpha & \sin\alpha\\ -\sin\alpha & \cos\alpha\end{pmatrix}
 \sum_e p_e\bm n_e\ell_e .
 \label{eq:loads}
\end{equation}
We use the same normals and lengths for both pressure fields. The absolute errors in Table~\ref{tab:airfrans_pressure_force_5pct} include only the pressure contributions to drag and lift.

For Fig.~\ref{fig:nu}, we estimate heat transfer at the heated bottom wall of the $[0,2]^2$ cavity from the outward derivative $-\partial T/\partial y$ of the dimensionless temperature. FlowBench gives cell averages $T_{j,k}$ in column $j$ and row $k$, numbered from zero. In each column we fit a quadratic whose averages over $[0,h]$, $[h,2h]$ and $[2h,3h]$ match those in the bottom three cells. Differentiating at $y=0$ gives
\begin{equation}
 \begin{gathered}
  \Nu_j=\frac{2T_{j,0}-3T_{j,1}+T_{j,2}}{h}, \\
  h=2/128,\quad
 \overline{\Nu}=\frac{1}{122}\sum_{j=3}^{124}\Nu_j .
 \end{gathered}
 \label{eq:nu}
\end{equation}
All three rows contain only fluid in every case. We use both temperature fields without smoothing or imposing a wall temperature. To avoid the corners, we average $\Nu_j$ over the central 122 columns. We then average $|\overline{\Nu}_{\rm pred}-\overline{\Nu}_{\rm ref}|/|\overline{\Nu}_{\rm ref}|$ over cases.

\subsection{Computational cost of reconstruction}
\label{app:cost}

A direct prediction costs $E+P+D$, where $E$, $P$ and $D$ denote the costs of encoding, processing and decoding. RF replaces the processor with eight evaluations of the latent velocity network per reconstruction. We encode the measurements once but decode the fields $K$ times. If one evaluation costs $V$, the total cost is $E+K(8V+D)$. Adding RF raises the parameter count from 6.38 to 10.79 million for SURF and from 29.65 to 46.98 million for AirfRANS. For Table~\ref{tab:inference-cost}, we count multiply-accumulates in linear layers and attention over 512 SURF snapshots and 200 airfoils. We include repeated key and value projections for blocks of up to 512 and 1024 queries, respectively. With the settings in Table~\ref{tab:training}, decoding alone accounts for 58.8\% of these operations in SURF and 96.5\% in AirfRANS.

After warm-up, we timed each setting once per case on an NVIDIA GeForce RTX 4090 (single precision, 20 cases per dataset). Timings included reconstruction from inputs on the GPU, transfer to the CPU, and calculation of the mean and standard deviation. We transferred each prediction before generating the next. Time grew nearly in proportion to $K$, while the peak GPU memory allocated by PyTorch across the 20 cases changed little. At 5\% sampling, the median time per SURF snapshot rose from 11~ms for a direct prediction to 220~ms for eight RF reconstructions. For AirfRANS it rose from 0.17~s to 2.86~s for 16 reconstructions. In separate tests on SURF and ObstacleFlow (Appendix~\ref{app:rates}), increasing $K$ from four to 16 had little effect on the mean error in each field (Table~\ref{tab:rf-draw-errors}). Independent groups of reconstructions agreed more often on which nodes had the largest sample standard deviations (Fig.~\ref{fig:rf-draws}). A direct prediction thus gives a quick estimate of the fields, while repeated RF reconstructions help locate large errors even without a reference field.

The cost of RF integration is independent of the number of queries $N_o$. In the decoder, attention scores and weighted sums cost $O(N_o M d)$ for cross-attention and $O(N_o^2 d)$ for self-attention. For the same 20 airfoils, we kept all 20\,000 geometry points. With 1000 sensors, increasing the number of queries from 1000 to 20\,000 raised the median time for a direct prediction from 10 to 174~ms. At 20\,000 queries, reducing the sensor count to 200 changed the median time by less than 1~ms. For these airfoils, the number of queries mattered far more than the number of sensors.
\begin{table*}[!htbp]
\caption{\label{tab:noise}Mean relative $L_2$ errors (\%) at 5\% sampling for 512 SURF and 516 ObstacleFlow snapshots. The last two columns give the mean increase from 0\% to 10\% noise and its 95\% confidence interval (CI), in percentage points.}
\begin{ruledtabular}
\begin{tabular}{llrrrrrc}
 & & \multicolumn{4}{c}{Relative $L_2$ error (\%) by noise level} & \multicolumn{2}{c}{Increase at 10\% noise (percentage points)} \\
\cline{3-6}\cline{7-8}
Dataset & Field & 0\% & 1\% & 5\% & 10\% & Mean & 95\% CI \\
\hline
SURF & $u$ & 16.20 & 16.20 & 16.40 & 17.23 & $1.03$ & $[0.63, 1.49]$ \\
 & $v$ & 18.37 & 18.38 & 18.64 & 19.39 & $1.02$ & $[0.65, 1.41]$ \\
 & $p$ & 35.72 & 35.83 & 39.80 & 45.65 & $9.93$ & $[1.93, 23.46]$ \\
 & $T$ & 10.77 & 10.77 & 10.81 & 11.03 & $0.26$ & $[0.08, 0.45]$ \\
\hline
ObstacleFlow & $u$ & 8.77 & 8.77 & 8.87 & 9.30 & $0.54$ & $[0.38, 0.71]$ \\
 & $v$ & 25.86 & 25.88 & 26.20 & 27.39 & $1.52$ & $[1.09, 2.08]$ \\
 & $p$ & 20.03 & 20.05 & 20.40 & 21.75 & $1.71$ & $[1.17, 2.37]$ \\
\end{tabular}
\end{ruledtabular}
\end{table*}

\section{Robustness to measurement noise}\label{app:noise}

To see how errors in the measured velocities affect the reconstructed fields, we add noise to $u$ and $v$ at inference. We use G3INR trained without added noise and keep the snapshots and sensor locations from the 5\% tests in Tables~\ref{tab:surf-rates} and~\ref{tab:obs-rates}. The operating conditions and reference fields remain unchanged. We draw independent Gaussian noise for each snapshot, sensor, and velocity component.

At sensor $i\in S$, we perturb each standardized component $\tilde w_i$ of the measured velocity, with $w\in\{u,v\}$, according to
\begin{equation}
 \begin{gathered}
  \tilde w_i^{(\eta)}=\tilde w_i+\eta s_w\xi_{iw}, \\
  s_w=\left(\frac{1}{|S|}\sum_{j\in S}\tilde w_j^2\right)^{1/2},
  \quad \xi_{iw}\sim\mathcal N(0,1).
 \end{gathered}
 \label{eq:noise}
\end{equation}
At $\eta=0.10$, the noise standard deviation is 10\% of $s_w$, the rms of that component over the sensors in this snapshot. To isolate the effect of noise level, we vary $\eta$ while keeping $\xi_{iw}$ and the eight initial RF states fixed. We average the eight reconstructions before computing errors in physical units over all nodes [Eq.~(\ref{eq:error})].

In Table~\ref{tab:noise}, we subtract the errors with clean measurements from those with 10\% noise for each snapshot, then round. We average these differences over all snapshots. To estimate how this mean varies with the choice of test geometries, we resample geometries with replacement 10\,000 times, keeping all snapshots and noise samples for each geometry.

At 1\% noise, no mean error changes by more than 0.11 percentage points. At 10\% noise, the mean increase stays below two percentage points for every field except pressure in SURF. In five snapshots from three pipes, the pressure error rises by over 100 percentage points. These five snapshots contribute 7.99 percentage points to the mean increase of 9.93. Noise has a modest effect on most fields, but the inferred pressure can be highly sensitive to it in individual pipe flows.

\renewcommand{\doibase}{https://doi.org/}
\let\AIPLink\href
\renewcommand{\href}[2]{\AIPLink{#1}{#2}}
\providecommand{\Eprint}[2]{%
  \begingroup
  \def\archiveurl{#1}%
  \patchcmd{\archiveurl}{http://arxiv.org/}{https://arxiv.org/}{}{}%
  \href{\archiveurl}{#2}%
  \endgroup}
\bibliography{references}

\end{document}